\documentclass[11pt]{amsart}
\usepackage{amssymb}
\usepackage{txfonts}
\usepackage[margin=1in]{geometry}
\usepackage{graphicx}
\usepackage{xcolor}
\usepackage{float}
\usepackage{mathtools}
\usepackage{booktabs}
\usepackage{array}
\usepackage{multirow}
\usepackage{tikz}
\usetikzlibrary{arrows.meta,positioning,calc}
\usepackage[colorlinks,linkcolor=black,citecolor=black,urlcolor=black,breaklinks]{hyperref}

\numberwithin{equation}{section}
\newtheorem{theorem}{Theorem}[section]
\newtheorem{proposition}[theorem]{Proposition}
\newtheorem{lemma}[theorem]{Lemma}
\newtheorem{corollary}[theorem]{Corollary}
\theoremstyle{remark}
\newtheorem{remark}[theorem]{Remark}

\providecommand{\dd}{\mathrm{d}}
\newcommand{\R}{\mathbb{R}}
\newcommand{\Rp}{\R_{\ge 0}}
\newcommand{\bPC}{\beta(P,C)}
\newcommand{\Rz}{\mathcal{R}_0}
\newcommand{\Ru}{\mathcal{R}_u}

\begin{document}

\title[Bioaugmented remediation as an environmentally transmitted infection]{Bioaugmented remediation as an environmentally transmitted infection:
  Threshold dynamics and dosing control}

\author{Arnav Krishnan}
\address{Los Altos High School, Los Altos, CA, USA}
\email{arnav.s.krishnan@gmail.com}

\author{Mohan Parthasarathy}
\address{Thomas Jefferson High School for Science and Technology, Alexandria, VA, USA}

\author{Padmanabhan Seshaiyer}
\address{Department of Mathematical Sciences, George Mason University, Fairfax, VA, USA}

\begin{abstract}
Bioaugmentation adds pollutant-degrading bacteria to contaminated water,
but the contamination they are meant to remove can also damage them. We
model this feedback as an environmentally transmitted infection of the
degrader population. Susceptible, intoxicated, and resistant bacteria
are coupled to two environmental agents: a pollutant-equivalent agent
that intoxicated cells shed and healthy cells consume, and a toxin that
intoxicated cells release when they lyse and that decays only
abiotically. The pollutant thus behaves like an environmental pathogen
whose hosts also remove it. Solutions exist globally, remain
nonnegative, and are bounded. The basic reproduction number is the sum
of a pollutant contribution and a toxin contribution. A unique endemic
equilibrium exists if and only if this number exceeds one, and the
disease-free equilibrium is locally stable when it is below one and
globally stable under a stronger sufficient condition. Because hosts
take up the pollutant, the pollutant contribution increases with host
density but stays bounded, whereas the toxin contribution is
proportional to host density. In simulations at illustrative parameters,
host uptake lowers the pollutant contribution and the toxin pathway
accounts for nearly all of the reproduction number. Without treatment,
solutions oscillate; removing toxin toxicity alone restores the disease-
free state. A protective agent, analogous to vaccination, moves
susceptible cells into a resistant class that still degrades pollutant
but does not reproduce. Constant dosing can bring the controlled
reproduction number below one, but high doses deplete the biomass. A
time-varying schedule computed from Pontryagin's maximum principle
lowers a finite-horizon objective relative to the best constant dose.
Sensitivity and identifiability analyses rank the parameters and test
their recovery from contaminant measurements.
\end{abstract}

\subjclass[2020]{Primary 34D20, 92D30; Secondary 49K15, 92D25}
\keywords{bioaugmentation; bioremediation; environmental transmission;
  basic reproduction number; optimal control;
  sensitivity analysis; structural identifiability}

\maketitle

\section{Introduction}\label{sec:intro}

Bioaugmentation is the addition of bacteria that degrade a contaminant
to a contaminated site, such as an aquifer or a bioreactor, where the
bacteria can grow and continue to remove the pollutant
\cite{alvarez-illman-2006,rittmann-mccarty-2001}. It has been applied to
aromatic hydrocarbons such as toluene and benzene \cite{tyagi-2011} and
supports the water-quality targets of United Nations Sustainable
Development Goal~6 \cite{un-sdg-2015}. Inoculated strains often fail to
establish, and toxicity of the contaminated environment is one of the
reasons \cite{goldstein-1985,elfantroussi-agathos-2005}.

The pollutant can also harm the bacteria introduced to remove it.
Aromatic hydrocarbons can disrupt bacterial membranes \cite{sikkema-1995},
and substrate-inhibition models such as Haldane--Andrews kinetics account for
reduced uptake at high concentrations \cite{andrews-1968}. Models of populations exposed to toxicants also represent toxins as
reducing reproduction and raising mortality
\cite{hallam-1983,freedman-shukla-1991,dong-2020}, and
toxicokinetic--toxicodynamic models of survival describe damage, repair,
and threshold effects in exposed organisms \cite{jager-2011}. Chemostat
models also describe competition in the presence of an inhibitor that one
of the competing populations can remove \cite{hsu-waltman-2004}. In addition,
bacterial growth and decline release dissolved organic material
\cite{kawasaki-benner-2006}, and hydrocarbon degradation can produce
intermediates whose biological effects are not captured by a
bulk-hydrocarbon measurement \cite{bekins-2020}. In wastewater treatment,
decay and lysis of biomass release soluble microbial products
\cite{barker-stuckey-1999}. Damaged cells may therefore release material that is
toxic to other cells.

This feedback can be represented with the structure of an infectious
disease transmitted through the environment. Compartmental epidemic models
\cite{kermack-mckendrick-1927,hethcote-2000} describe many pathogens that
spread indirectly, through an environmental reservoir into which infected
hosts shed the pathogen and from which susceptible hosts acquire
infection.
Cholera, with its aquatic reservoir, is the standard example
\cite{codeco-2001,tien-earn-2010}. Recent cholera models add direct
transmission, spatial heterogeneity, and vaccination and sanitation
controls \cite{song-2020,wang-nie-2024}, and the same structure describes
environmental infection in livestock brucellosis \cite{yue-2023}. In these
models the reservoir is usually cleared only by its own decay, and when
several routes act together, each contributes a separate term to the
basic reproduction number \cite{tien-earn-2010}. Some pathogens are
released only when infected hosts die, as for many insect viruses
\cite{anderson-may-1981} and for bacteriophages released when their
bacterial hosts lyse \cite{levin-1977,beretta-kuang-1998}. In other systems, hosts that take up infective material also remove it
from the environment.
Bacteriophages are lost when they adsorb to bacteria
\cite{levin-1977,smith-thieme-2012}, and \emph{Daphnia} acquire fungal
spores by filter feeding \cite{hall-2007}. In models of the
\emph{Daphnia} system, spore consumption changes how transmission depends
on host density \cite{civitello-2013}. Hosts that remove an agent without
becoming infected act as sinks that lower transmission
\cite{keesing-2006}.

We apply this approach to bioaugmented remediation. Following the
compartmental approach, we divide the degrader bacteria into susceptible,
intoxicated, and resistant classes. Susceptible cells reproduce and
degrade pollutant, whereas intoxicated cells have been damaged and perform
neither function. Resistant cells are protected from damage and continue
degrading pollutant, but do not reproduce. Intoxicated cells release
pollutant-equivalent material and, when they lyse, a secondary chemical
toxin, and both agents damage susceptible cells. In this sense the pollutant plays the role of an environmental pathogen.
In contrast to the reservoir in most environmental-transmission models, it
is also consumed by the healthy cells that it intoxicates, and when the
degraders are effective, this uptake is its main route of removal. The toxin has no biological sink and is removed only by
abiotic decay. Both agents act on the same susceptible class, so the two
routes are coupled through a single intoxicated compartment. The model is
an idealized description of toxicity feedback, without a specified
organism or contaminant. Intoxication is chemical damage and involves
no replicating agent, so the analogy with infection is structural. The
model nevertheless has the compartmental form and threshold structure of
an environmentally transmitted disease, and the same methods of analysis
apply.

The model is intended to inform qualitative questions that arise in
designing a bioaugmentation treatment. The degraders are the treatment itself, so damage to them
lowers the rate at which the contaminant is removed. We ask how
toxicity feedback limits the degrader population, which contaminant
pathway most affects that limit, and how a protective agent should be
dosed over a finite treatment period. To address these questions we use three standard tools of epidemic modeling: a
threshold for sustained intoxication, the sensitivity of this threshold
to each process rate, and optimal control of the protective dose. The release of toxic material by damaged cells is what distinguishes
the model from the toxicant--population and toxicokinetic--toxicodynamic
models cited above, in which the toxicant comes from an external source.
With release, damage can spread from cell to cell, and a reproduction
number decides whether it persists. For epidemic theory, the model is an
example in which only one of two coupled environmental routes has a host
sink, so that the two contributions to the basic reproduction number
depend differently on host density.

We formulate a five-compartment model that couples degrader population
dynamics to two environmental transmission routes, only one of which is
consumed by the hosts (Section~\ref{sec:model}). To our knowledge,
epidemic models have not previously been applied to bioaugmentation. In
Section~\ref{sec:analysis} we prove that the model is well posed and
derive a basic reproduction number $\Rz=\mathcal R_P+\mathcal R_C$ with
separate pollutant and toxin contributions
\cite{diekmann-1990,vandendriessche-watmough-2002}. We show that a unique
endemic equilibrium exists if and only if $\Rz>1$, establish local
stability of the disease-free equilibrium, and give a sufficient condition
for its global stability. Host uptake
makes the pollutant contribution saturate in the host density, as for
pathogens whose free-living infective stages are consumed by their hosts
\cite{anderson-may-1981}, so $\mathcal R_P$ stays below
$\alpha\beta_P/(A\eta)$ for every carrying capacity, whereas
$\mathcal R_C$ grows in proportion to it (Section~\ref{sec:coupling}).   Sections~\ref{sec:numerics} and~\ref{sec:params} report
simulations, mechanism ablations, global
sensitivity, and identifiability. Section~\ref{sec:control} computes a
dosing schedule for a protective agent with Pontryagin's maximum principle
\cite{pontryagin-1962,fleming-rishel-1975} and a forward-backward sweep
\cite{lenhart-workman-2007}. In contrast to vaccination in most epidemic
control problems, the dose protects the hosts that remove the pollutant
but stops them from reproducing, so the schedule must balance protection
against regrowth of the degrader population.
Section~\ref{sec:discussion} discusses the results and the modeling
assumptions, and Section~\ref{sec:conclusion} concludes.

\section{Model formulation}\label{sec:model}

\subsection{Compartments and assumptions}\label{sec:compartments}

We assume a well-mixed volume and describe each quantity as a function of
time. Table~\ref{tab:symbols} defines the five compartments and the
parameters. The total
bacterial biomass is $N=S+I+R$.

We take the per-cell exposure rate to be linear in both contaminants,
\begin{equation}\label{eq:beta}
  \bPC=\beta_0\bigl(\omega_P P+\omega_C C\bigr),
  \qquad
  \beta_P\coloneqq\beta_0\omega_P,\quad \beta_C\coloneqq\beta_0\omega_C.
\end{equation}
Here $\beta_0$ sets the overall toxicity scale, and $\omega_P$ and $\omega_C$
weight the pollutant and toxin contributions. The total intoxication rate is $\bPC S$, the per-cell exposure
rate multiplied by susceptible biomass. In the epidemic analogy, $\bPC$
is the force of infection, with one term for each environmental route.

Only susceptible cells reproduce. Their growth is logistic, with intrinsic
rate $r$ and carrying capacity $K$ for the total biomass $N$. Growth does
not depend on $P$, so the pollutant is not the growth substrate. This
corresponds to cometabolic degradation, in which the degraders grow on
another substrate and transform the pollutant without gaining energy from
it \cite{criddle-1993}. We therefore have in mind a system, such as a
bioreactor, in which a separately supplied growth substrate maintains the
carrying capacity $K$ and the biomass and contaminants are not washed
out. Susceptible and
resistant cells degrade pollutant at the same per-capita rate $\eta$, giving
the removal term $\eta(S+R)P$. All three bacterial classes have baseline death
rate $\delta$. Intoxicated cells either repair at rate $\gamma$ and enter the
resistant class, or are lost through lysis or baseline death. They do not
return to the susceptible class, and resistance is permanent. We treat
the resistant class as a stress-tolerant state in which cells do not
divide. This is a simplification, since solvent-tolerant bacteria usually
keep growing \cite{ramos-2002} and cells repaired after damage by
trichloroethylene form colonies \cite{yeager-2001}. Section~\ref{sec:Ru}
shows which results depend on it, and Section~\ref{sec:discussion}
discusses the other assumptions.

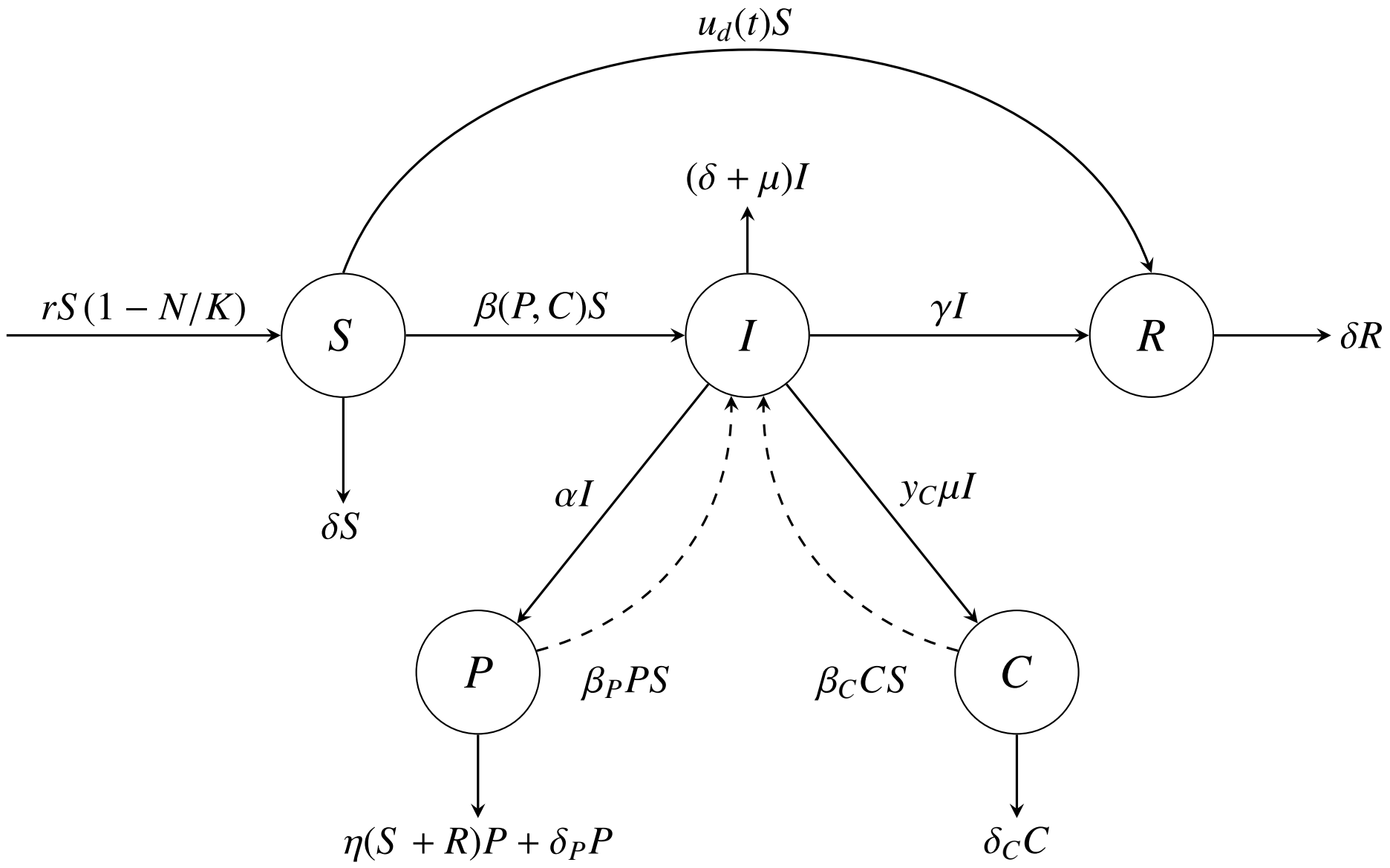
\begin{figure}[!htbp]
  \centering
  \begin{tikzpicture}[
    compartment/.style={circle,draw,minimum size=11mm,inner sep=0pt,font=\large},
    flow/.style={->,>=stealth,line width=0.6pt},
    rate/.style={font=\small,inner sep=2pt}
  ]
            \node[compartment] (S) at (0,0) {$S$};
    \node[compartment] (I) at (3.6,0) {$I$};
    \node[compartment] (R) at (7.2,0) {$R$};
    \node[compartment] (P) at (1.2,-3.0) {$P$};
    \node[compartment] (C) at (6.0,-3.0) {$C$};
    \draw[flow] (-3.0,0) -- node[above,rate] {$rS(1-N/K)$} (S);
    \draw[flow] (S) -- node[above,rate] {$\beta(P,C)S$} (I);
    \draw[flow] (I) -- node[above,rate] {$\gamma I$} (R);
    \draw[flow] (S.north) to[out=70,in=110] node[above,rate] {$u_d(t)S$} (R.north);
    \draw[flow] (I) -- node[above left,rate,pos=0.55] {$\alpha I$} (P);
    \draw[flow] (I) -- node[above right,rate,pos=0.55] {$y_C\mu I$} (C);
    \draw[flow] (S) -- ++(0,-1.5) node[below,rate] {$\delta S$};
    \draw[flow] (I) -- ++(0,1.15) node[above,rate] {$(\delta+\mu)I$};
    \draw[flow] (R) -- ++(1.6,0) node[right,rate] {$\delta R$};
    \draw[flow] (P) -- ++(0,-1.3) node[below,rate] {$\eta(S+R)P+\delta_PP$};
    \draw[flow] (C) -- ++(0,-1.3) node[below,rate] {$\delta_CC$};
    \draw[flow,dashed] (P.20) to[bend right=38] (I.255);
    \draw[flow,dashed] (C.160) to[bend left=38] (I.285);
    \node[rate] at (2.55,-3.1) {$\beta_PPS$};
    \node[rate] at (4.65,-3.1) {$\beta_CCS$};
  \end{tikzpicture}
  \caption{Flow diagram of \eqref{eq:model}. Solid arrows between
    bacterial compartments are transfers of biomass, solid arrows into $P$
    and $C$ are releases by intoxicated cells, and arrows without a target
    compartment are growth or losses. Dashed arrows show intoxication of
    susceptible cells by each contaminant and do not transfer contaminant
    into biomass. Only the pollutant has a biological sink, uptake by $S$
    and $R$.}
  \label{fig:flow}
\end{figure}

The protective agent, analogous to vaccination, transfers susceptible
cells to the resistant class at rate $u_d(t)\in[0,u_{d,\max}]$. The agent is
left unspecified; encapsulation of the cells and pre-adaptation to the
contaminant are possible examples. The model is
\begin{subequations}\label{eq:model}
\begin{align}
  \frac{\dd S}{\dd t} &= rS\Bigl(1-\frac{N}{K}\Bigr)-\bPC\,S-\delta S-u_dS,
    \label{eq:S}\\[2pt]
  \frac{\dd I}{\dd t} &= \bPC\,S-(\gamma+\mu+\delta)\,I, \label{eq:I}\\[2pt]
  \frac{\dd R}{\dd t} &= \gamma I+u_dS-\delta R, \label{eq:R}\\[2pt]
  \frac{\dd P}{\dd t} &= -\eta (S+R)P-\delta_P P+\alpha I, \label{eq:P}\\[2pt]
  \frac{\dd C}{\dd t} &= y_C\mu I-\delta_C C. \label{eq:C}
\end{align}
\end{subequations}
Table~\ref{tab:symbols} lists the parameters, and
Figure~\ref{fig:flow} shows the transfers and feedbacks. We refer to
\eqref{eq:model} with $u_d\equiv0$ as the uncontrolled model.

The source term $\alpha I$ represents material that damaged cells return
to the water, such as dissolved organic material
\cite{kawasaki-benner-2006} and toxic intermediates of incomplete
degradation \cite{bekins-2020}. Soluble microbial products released by
decay and lysis are mostly biodegradable rather than toxic
\cite{barker-stuckey-1999}, so this release is a modeling hypothesis, and
the pollutant route depends on it. Accordingly, $P$ measures
pollutant-equivalent toxicity rather than the mass of the original
contaminant. Section~\ref{sec:baseline} separates the two parts of $P$. Release of the
toxin at lysis is likewise a hypothesis, and no specific compound is
assumed. The model has no external pollutant input and describes
treatment after a single contamination event with $P(0)>0$. At an endemic
equilibrium (Section~\ref{sec:equilibria}), release from intoxicated cells
sustains a positive pollutant-equivalent level, which represents
persistent residual toxicity and not persistence of the original
compound.

Table~\ref{tab:analogy} lists the correspondence between the terms of
\eqref{eq:model} and those of environmental-transmission epidemic models.

\begin{table}[!htbp]
  \centering\small
  \caption{Symbols and units in \eqref{eq:model}. Here $X$ denotes a
    biomass-density unit, $Q_P$ pollutant concentration, and $Q_C$
    chemical toxin concentration.}
  \label{tab:symbols}
    \begin{tabular}{@{}l>{\raggedright\arraybackslash}p{0.6\textwidth}l@{}}
    \toprule
    Symbol & Definition & Units\\
    \midrule
    $S$ & Susceptible biomass: healthy degraders that reproduce, consume
      pollutant, and can be damaged & $X$\\
    $I$ & Intoxicated biomass: damaged degraders that neither reproduce nor
      degrade pollutant & $X$\\
    $R$ & Resistant biomass: degraders protected by repair or treatment,
      which consume pollutant but do not reproduce & $X$\\
    $N$ & Total biomass $S+I+R$ & $X$\\
    $P$ & Pollutant-equivalent concentration: the original contaminant and
      material released by damaged cells & $Q_P$\\
    $C$ & Chemical toxin concentration & $Q_C$\\
    \midrule
    $r$ & Intrinsic growth rate & $\mathrm{time}^{-1}$\\
    $K$ & Carrying capacity & $X$\\
    $\delta$ & Baseline death rate & $\mathrm{time}^{-1}$\\
    $\gamma$ & Repair rate, $I\to R$ & $\mathrm{time}^{-1}$\\
    $\mu$ & Lysis rate of intoxicated cells & $\mathrm{time}^{-1}$\\
    $\delta_P$ & Abiotic pollutant decay rate & $\mathrm{time}^{-1}$\\
    $\delta_C$ & Abiotic toxin decay rate & $\mathrm{time}^{-1}$\\
    $\alpha$ & Pollutant-equivalent release per intoxicated biomass
      & $Q_P X^{-1}\mathrm{time}^{-1}$\\
    $y_C$ & Toxin yield per lysed biomass & $Q_C X^{-1}$\\
    $\eta$ & Pollutant degradation coefficient & $X^{-1}\mathrm{time}^{-1}$\\
    $\beta_0$ & Overall toxicity scale & $\mathrm{time}^{-1}$\\
    $\omega_P$, $\omega_C$ & Pollutant and toxin weights in \eqref{eq:beta}
      & $Q_P^{-1}$, $Q_C^{-1}$\\
    $\beta_P=\beta_0\omega_P$ & Pollutant toxicity coefficient
      & $Q_P^{-1}\mathrm{time}^{-1}$\\
    $\beta_C=\beta_0\omega_C$ & Chemical toxin toxicity coefficient
      & $Q_C^{-1}\mathrm{time}^{-1}$\\
    $u_d$, $u_{d,\max}$ & Protective dosing rate and its cap
      & $\mathrm{time}^{-1}$\\
    \bottomrule
  \end{tabular}
\end{table}

\begin{table}[!htbp]
  \centering\small
  \caption{Terms of \eqref{eq:model} and their counterparts in
    environmental-transmission epidemic models.}
  \label{tab:analogy}
  \begin{tabular}{@{}>{\raggedright\arraybackslash}p{0.36\textwidth}
                  >{\raggedright\arraybackslash}p{0.56\textwidth}@{}}
    \toprule
    Model term & Epidemic counterpart\\
    \midrule
    Intoxication $\bPC S$ & Infection through contact with two
      environmental reservoirs, with force of infection $\bPC$\\
    Pollutant release $\alpha I$ & Shedding of a pathogen by infected
      hosts \cite{codeco-2001,tien-earn-2010}\\
    Toxin release $y_C\mu I$ & Release of an infective agent at host death,
      as for insect viruses and bacteriophages
      \cite{anderson-may-1981,beretta-kuang-1998}\\
    Uptake $\eta(S+R)P$ & Removal of the agent by the hosts, with
      resistant cells acting as sinks \cite{hall-2007,keesing-2006}\\
    Repair $\gamma I$ & Recovery with permanent immunity\\
    Protective dose $u_dS$ & Vaccination, except that protected cells do
      not reproduce\\
    \bottomrule
  \end{tabular}
\end{table}

\subsection{Two coupled transmission routes}\label{sec:routes}

The dashed arrows in Figure~\ref{fig:flow} close the two feedback loops
through which intoxicated cells cause further intoxication. In the pollutant loop,
intoxicated cells release pollutant at rate $\alpha I$, and the returned
pollutant contributes $\beta_PPS$ to further intoxication. In the toxin
loop, lysis releases toxin at rate $y_C\mu I$, and toxin contributes
$\beta_CCS$ to intoxication.

The two loops differ in how the agent is removed. Susceptible and
resistant cells consume pollutant through $\eta(S+R)P$, so the hosts that
the pollutant intoxicates also clear it. Resistant cells clear it without
being intoxicated. The toxin decays only at rate $\delta_C C$. This
two-way coupling between the degrader population and the pollutant
distinguishes \eqref{eq:model} from cholera-type
environmental-transmission models, in which the reservoir is usually
removed only by its own decay \cite{codeco-2001,tien-earn-2010}. Hosts also clear the
agent in phage--bacteria and \emph{Daphnia}--spore models
\cite{smith-thieme-2012,civitello-2013}. In \eqref{eq:model}, only one of
the two routes has this host sink.
Sections~\ref{sec:R0} and~\ref{sec:coupling} show how this difference
separates the contributions of the two routes to the reproduction number.

\subsection{Nondimensionalization}\label{sec:nondim}

We scale time by the growth rate, biomass by the carrying capacity, and
the concentrations by the release scales $P_0$ and $C_0$, which are the
amounts released by intoxicated biomass $K$ over one growth time $1/r$,
\begin{equation}\label{eq:scales}
\begin{aligned}
  \tau&=rt, & (S,I,R)&=K(s,i,\varrho),\\
  P&=P_0p, & P_0&=\frac{\alpha K}{r},\\
  C&=C_0c, & C_0&=\frac{y_C\mu K}{r}.
\end{aligned}
\end{equation}
The dimensionless dose is $u=u_d/r$, with cap
$u_{\max}=u_{d,\max}/r$. The eight parameter groups are
\begin{equation}\label{eq:groups}
\begin{aligned}
 \phi&=\frac{\delta}{r}, & \bar\gamma&=\frac{\gamma}{r}, & \bar\mu&=\frac{\mu}{r},\\
 \phi_P&=\frac{\delta_P}{r}, & \phi_C&=\frac{\delta_C}{r}, & \bar\eta&=\frac{\eta K}{r},\\
 b_P&=\frac{\beta_P\alpha K}{r^2}, & b_C&=\frac{\beta_Cy_C\mu K}{r^2}.
\end{aligned}
\end{equation}
We write $n=s+i+\varrho$ and $b(p,c)=b_Pp+b_Cc$. Substituting
\eqref{eq:scales} into \eqref{eq:model} gives the dimensionless model
\begin{subequations}\label{eq:nondim}
\begin{align}
  \frac{\dd s}{\dd\tau} &=s(1-n)-b(p,c)\,s-\phi s-us,\\
  \frac{\dd i}{\dd\tau} &=b(p,c)\,s-(\bar\gamma+\bar\mu+\phi)\,i,\\
  \frac{\dd \varrho}{\dd\tau} &=\bar\gamma i+us-\phi \varrho,\\
  \frac{\dd p}{\dd\tau} &=i-\bar\eta(s+\varrho)p-\phi_Pp,\\
  \frac{\dd c}{\dd\tau} &=i-\phi_Cc.
\end{align}
\end{subequations}
Both $b_P$ and $b_C$ are proportional to $\beta_0$,
so multiplying them by a common factor gives the toxicity sweep in
Section~\ref{sec:beta}.

Table~\ref{tab:nominal} lists the baseline dimensionless parameters. These
values were chosen to illustrate the model behavior and have not been
fitted to experimental data. For degraders with maximal growth rates of
0.1--0.5~h$^{-1}$, typical of aerobic heterotrophs
\cite{rittmann-mccarty-2001}, one unit of $\tau$ is 2--10~h, so the
oscillation period of about 38 units found in Section~\ref{sec:baseline}
is 3--16 days. The sensitivity ranges are uniform sampling
intervals of $\pm25\%$ about the baseline values, used in the Sobol study
of Section~\ref{sec:sobol}. They are neither confidence intervals nor
biological bounds.
The coefficients $(a_1,a_2,a_3,a_4)$ set the relative penalties on
intoxicated biomass, pollutant, toxin, and dosing effort in the objective
of Section~\ref{sec:problem}.

\begin{table}[!htbp]
  \centering\small
  \caption{Baseline values for simulations and dosing control. All values
    are assumed and are not derived from measurements.}
  \label{tab:nominal}
  \begin{tabular}{@{}llllc@{}}
    \toprule
    Group & Parameter & Definition & Value & Sensitivity range\\
    \midrule
    \multirow{5}{*}{Rates}
      & $\phi$        & Baseline cell death
        & $0.05$ & $[0.0375,\,0.0625]$\\
      & $\bar\gamma$  & Repair, $I\to R$
        & $0.10$ & $[0.075,\,0.125]$\\
      & $\bar\mu$     & Lysis of intoxicated cells
        & $0.40$ & $[0.30,\,0.50]$\\
      & $\phi_P$      & Abiotic pollutant decay
        & $0.02$ & $[0.015,\,0.025]$\\
      & $\phi_C$      & Abiotic toxin decay
        & $0.10$ & $[0.075,\,0.125]$\\
    \midrule
    \multirow{3}{*}{Coupling}
      & $b_P$         & Pollutant toxicity coupling
        & $0.50$ & $[0.375,\,0.625]$\\
      & $b_C$         & Toxin toxicity coupling
        & $1.50$ & $[1.125,\,1.875]$\\
      & $\bar\eta$    & Biological degradation
        & $1.20$ & $[0.90,\,1.50]$\\
    \midrule
    \multirow{2}{*}{Cost and cap}
      & $(a_1,a_2,a_3,a_4)$ & Objective coefficients
        & $(1,1,1,0.5)$ & Fixed\\
      & $u_{\max}$    & Dosing-rate cap
        & $1$ & Fixed\\
    \midrule
    Initial state
      & $x_0$ & Initial state
        & $(0.2,\,0,\,0,\,1,\,0)$ & Fixed\\
    \bottomrule
  \end{tabular}
\end{table}

\section{Mathematical analysis}\label{sec:analysis}

We first establish existence, uniqueness, nonnegativity, and boundedness
of solutions. We then derive the basic reproduction number, examine how
host uptake shapes its pollutant contribution, and use it to study
equilibrium existence and stability. Section~\ref{sec:Ru} extends the
threshold calculation to constant dosing.

The analysis uses the dimensional model \eqref{eq:model},
so that the parameters retain their biological meanings. The results
also apply to \eqref{eq:nondim} under \eqref{eq:groups}, and we state
their baseline values in dimensionless form. The computations in
Sections~\ref{sec:numerics}--\ref{sec:control} use \eqref{eq:nondim}. We take $u_d\equiv0$ throughout
except in Section~\ref{sec:Ru}, where a constant dose is restored. We write
$\mathbf x=(S,I,R,P,C)$ and $\mathbf f(\mathbf x)$ for the right-hand side, so
the model is $\dd\mathbf x/\dd t=\mathbf f(\mathbf x)$. All parameters are
positive. We assume the viability condition
\begin{equation}\label{eq:viability}
  r>\delta,
\end{equation}
which ensures that the degraders persist in the absence of
contaminants. We further define
\begin{equation}\label{eq:AS0}
  A\coloneqq\gamma+\mu+\delta,\qquad
  S_0\coloneqq\frac{K(r-\delta)}{r}.
\end{equation}
Here $A$ is the total per-capita exit rate from the intoxicated compartment and
$S_0$ is the biomass at which logistic growth balances death:
$r(1-S_0/K)=\delta$.

\subsection{Well-posedness, nonnegativity, and boundedness}\label{sec:wellposed}

\begin{lemma}[Local existence and uniqueness]\label{thm:exist}
For every $\mathbf x(0)\in\R^5$ there is a $T>0$ such that
$\frac{\dd \mathbf x}{\dd t}=\mathbf f(\mathbf x)$ has a unique solution
$\mathbf x\in C^1\bigl([0,T);\R^5\bigr)$.
\end{lemma}

\begin{proof}
Each component of $\mathbf f$ is a polynomial in $(S,I,R,P,C)$, so
$\mathbf f\in C^\infty(\R^5;\R^5)$. Then $\mathbf f$ is locally
Lipschitz, and the Picard--Lindel\"of theorem \cite{perko-2001} applies.
\end{proof}

\begin{lemma}[Nonnegativity]\label{thm:pos}
If $\mathbf x(0)\in\Rp^5$, then $\mathbf x(t)\in\Rp^5$ for every $t$ in the
interval of existence.
\end{lemma}

\begin{proof}
On the boundary of $\Rp^5$, the equations give
\[
 \left.\frac{\dd S}{\dd t}\right|_{S=0}=0,\qquad
 \left.\frac{\dd I}{\dd t}\right|_{I=0}=(\beta_PP+\beta_CC)S\ge0,
\]
\[
 \left.\frac{\dd R}{\dd t}\right|_{R=0}=\gamma I\ge0,\qquad
 \left.\frac{\dd P}{\dd t}\right|_{P=0}=\alpha I\ge0,\qquad
 \left.\frac{\dd C}{\dd t}\right|_{C=0}=y_C\mu I\ge0.
\]
Each component has a nonnegative derivative when it is zero and the
other components are nonnegative. Since $\mathbf f$ is locally
Lipschitz, $\Rp^5$ is then positively invariant
\cite[Appendix~B]{smith-waltman-1995}, so $\mathbf x(t)\in\Rp^5$
throughout the interval of existence.
\end{proof}

\begin{theorem}[Boundedness]\label{thm:bdd}
For nonnegative initial data, the solution is bounded and
$\limsup_{t\to\infty}N(t)\le S_0$. The compact set
\begin{equation}\label{eq:Omega}
  \Omega=\Bigl\{(S,I,R,P,C)\in\Rp^5:\ N\le S_0,\quad
  P\le\tfrac{\alpha S_0}{\delta_P},\quad C\le\tfrac{y_C\mu S_0}{\delta_C}\Bigr\}
\end{equation}
is positively invariant and attracts every solution with nonnegative
initial data, in the sense that $\operatorname{dist}(\mathbf x(t),\Omega)\to0$.
\end{theorem}

\begin{proof}
Summing the bacterial equations gives
\[
 \frac{\dd N}{\dd t}=rS(1-N/K)-\delta N-\mu I.
\]
For $N\ge K$, $\dd N/\dd t\le-\delta N$, so
$N\le M:=\max\{N(0),K\}$. Linear comparison then gives
\[
 P(t)\le\max\{P(0),\alpha M/\delta_P\},\qquad
 C(t)\le\max\{C(0),y_C\mu M/\delta_C\}.
\]
These bounds exclude finite-time blow-up, so the solution is global
\cite{perko-2001}.

The same estimate for $N\ge K$ implies that the solution reaches the
invariant region $N\le K$ in finite time. There,
\[
 \frac{\dd N}{\dd t}\le(r-\delta)N-\frac rK N^2,
\]
so logistic comparison yields $\limsup N\le S_0$.
For every $\varepsilon>0$, eventually $I\le N\le S_0+\varepsilon$.
Linear comparison in the contaminant equations, followed by
$\varepsilon\to0^+$, gives
\[
 \limsup P\le\frac{\alpha S_0}{\delta_P},\qquad
 \limsup C\le\frac{y_C\mu S_0}{\delta_C}.
\]
Hence $\operatorname{dist}(\mathbf x(t),\Omega)\to0$.

To check invariance, take $\mathbf x\in\Omega$.
On $N=S_0$, the logistic bound gives $\dd N/\dd t\le0$.
At $P=\alpha S_0/\delta_P$ and $C=y_C\mu S_0/\delta_C$,
respectively,
\[
 \left.\frac{\dd P}{\dd t}\right|_{P=\alpha S_0/\delta_P}
 \le\alpha(I-S_0)\le0,\qquad
 \left.\frac{\dd C}{\dd t}\right|_{C=y_C\mu S_0/\delta_C}
 =y_C\mu(I-S_0)\le0.
\]
These inequalities and Lemma~\ref{thm:pos} give
$\mathbf x(t)\in\Omega$ whenever $\mathbf x(0)\in\Omega$.
\end{proof}

\begin{corollary}[Global existence]\label{cor:global}
For every $\mathbf x(0)\in\Rp^5$ the solution exists for all $t\ge0$.
\end{corollary}

\begin{proof}
By Lemma~\ref{thm:pos} and Theorem~\ref{thm:bdd}, the solution remains in a
compact subset of $\Rp^5$. A solution confined to a compact set cannot blow up
in finite time \cite{perko-2001}.
\end{proof}

\subsection{The basic reproduction number}\label{sec:R0}

We use the next-generation method
\cite{diekmann-1990,vandendriessche-watmough-2002}. For $\mathbf y=(I,P,C)$,
we separate new intoxications from other transitions as
\begin{equation}\label{eq:FVvec}
 \mathcal F=\begin{pmatrix}(\beta_PP+\beta_CC)S\\0\\0\end{pmatrix},
 \qquad
 \mathcal V=\begin{pmatrix}AI\\(\eta(S+R)+\delta_P)P-\alpha I\\
 \delta_CC-y_C\mu I\end{pmatrix}.
\end{equation}
Only entry into $I$ counts as a new intoxication. Differentiating with
respect to $\mathbf y$ at the disease-free equilibrium
$E_1=(S_0,0,0,0,0)$ (Section~\ref{sec:equilibria}) gives
\begin{equation}\label{eq:FV}
 F=\left.\frac{\partial\mathcal F}{\partial\mathbf y}\right|_{E_1},
 \qquad
 V=\left.\frac{\partial\mathcal V}{\partial\mathbf y}\right|_{E_1}.
\end{equation}
Here
\[
 F=\begin{pmatrix}0&\beta_PS_0&\beta_CS_0\\0&0&0\\0&0&0\end{pmatrix},
 \qquad
 V=\begin{pmatrix}A&0&0\\-\alpha&\eta S_0+\delta_P&0\\
   -y_C\mu&0&\delta_C\end{pmatrix}.
\]
The next-generation matrix $\mathcal K=FV^{-1}$ has only one nonzero row,
so its eigenvalues are $\mathcal K_{11}$ and a double zero, and
$\Rz=\rho(\mathcal K)=\mathcal K_{11}$.

\begin{proposition}[Basic reproduction number]\label{thm:R0}
The basic reproduction number of \eqref{eq:model} at $u_d\equiv0$ is
\begin{equation}\label{eq:R0}
  \Rz=\rho(\mathcal K)
   =\frac{S_0}{\gamma+\mu+\delta}
    \left(\frac{\alpha\beta_P}{\eta S_0+\delta_P}
        +\frac{y_C\mu\beta_C}{\delta_C}\right)
   =\mathcal R_P+\mathcal R_C,
\end{equation}
where
\begin{equation}\label{eq:RPRC}
  \mathcal R_P=\frac{\alpha\beta_PS_0}{(\gamma+\mu+\delta)(\eta S_0+\delta_P)},
  \qquad
  \mathcal R_C=\frac{y_C\mu\beta_CS_0}{(\gamma+\mu+\delta)\delta_C}.
\end{equation}
\end{proposition}

The two terms correspond to the two loops in Figure~\ref{fig:flow}. An
intoxicated cell remains in that class for an average time $1/A$ and
releases pollutant at rate $\alpha$. Each unit of pollutant remains for an
average time $1/(\eta S_0+\delta_P)$ and intoxicates cells at rate
$\beta_PS_0$. Their product, $\mathcal R_P$, is the expected number of
secondary intoxications through the pollutant route near the disease-free
equilibrium. The toxin contribution $\mathcal R_C$ has the same structure,
with source rate $y_C\mu$ and removal rate $\delta_C$. Because both routes
lead back to the single intoxicated class, their contributions add, as
for the multiple routes of a waterborne pathogen \cite{tien-earn-2010}.

\subsection{Host uptake and the coupling of the pollutant route}\label{sec:coupling}

The pollutant residence time $1/(\eta S_0+\delta_P)$ in
\eqref{eq:RPRC} depends on the host biomass, while the toxin residence
time $1/\delta_C$ does not. To isolate the effect of host uptake, define
\begin{equation}\label{eq:theta}
  \theta\coloneqq\frac{\eta S_0}{\eta S_0+\delta_P}\in(0,1),
  \qquad
  \mathcal R_P^{(0)}\coloneqq\frac{\alpha\beta_PS_0}{A\delta_P}.
\end{equation}
Here $\theta$ is the fraction of the per-unit pollutant removal rate at
$E_1$ that is due to the degraders, and $\mathcal R_P^{(0)}$ is the pollutant contribution of the
same model with $\eta=0$, in which, as in standard
environmental-transmission models, the reservoir is removed only by decay.

\begin{proposition}[Host uptake and the pollutant route]\label{prop:coupling}
Assume \eqref{eq:viability}.
\begin{enumerate}
\item[(a)] $\mathcal R_P=(1-\theta)\,\mathcal R_P^{(0)}$ and
  $\mathcal R_P=\theta\,\dfrac{\alpha\beta_P}{A\eta}$.
\item[(b)] Let the carrying capacity $K$ vary with all other parameters
  fixed, so that $S_0$ is proportional to $K$. Then $\mathcal R_C$ and
  $\mathcal R_P^{(0)}$ are proportional to $S_0$, whereas $\mathcal R_P$ is
  strictly increasing in $S_0$ and satisfies
  \[
   \mathcal R_P<\frac{\alpha\beta_P}{A\eta},\qquad
   \lim_{S_0\to\infty}\mathcal R_P=\frac{\alpha\beta_P}{A\eta}.
  \]
\item[(c)] If $\alpha\beta_P\le A\eta$, then $\mathcal R_P<1$ for every
  carrying capacity.
\end{enumerate}
\end{proposition}

\begin{proof}
(a) Since $1-\theta=\delta_P/(\eta S_0+\delta_P)$, multiplying
$\mathcal R_P^{(0)}$ by $1-\theta$ gives \eqref{eq:RPRC}; likewise
$\theta\,\alpha\beta_P/(A\eta)=\alpha\beta_PS_0/\bigl(A(\eta S_0+\delta_P)\bigr)$.
(b) The constants $A$, $\delta_C$, and $\delta_P$ do not depend on $K$,
so $\mathcal R_C$ and $\mathcal R_P^{(0)}$ are linear in $S_0$. For
$\mathcal R_P$,
\[
 \frac{\partial\mathcal R_P}{\partial S_0}
 =\frac{\alpha\beta_P\delta_P}{A(\eta S_0+\delta_P)^2}>0,
\]
and by (a) $\mathcal R_P=\theta\,\alpha\beta_P/(A\eta)$ with $\theta<1$ and
$\theta\to1$ as $S_0\to\infty$.
(c) follows from (b).
\end{proof}

To interpret the bound, note that an intoxicated cell sheds
$\alpha/A$ units of pollutant over its intoxicated lifetime, and each unit
consumed by susceptible cells causes $\beta_P/\eta$ intoxications, so
$\alpha\beta_P/(A\eta)$ is the reproduction number of the pollutant route
when the degraders remove all of the pollutant. When a reservoir is
removed only by decay, as the toxin is here and as the pollutant would be
with $\eta=0$, its route contribution is proportional to the susceptible
biomass at the disease-free equilibrium. Host uptake alters this dependence for
the pollutant route. Additional degraders provide both additional targets
and additional sinks, so $\mathcal R_P$ saturates. Saturation of this kind,
with a ceiling that does not depend on host density, is classical for
pathogens whose free-living infective stages are lost by uptake into hosts
\cite{anderson-may-1981}, and it also occurs in phage--bacteria models,
where adsorption to bacteria removes free phage
\cite{smith-thieme-2012}. Here the toxin route has no host
sink, so the two contributions scale differently with host density, and
the toxin route dominates the threshold at high density.

\begin{figure}[!htbp]
  \centering
  \includegraphics[width=0.70\textwidth]{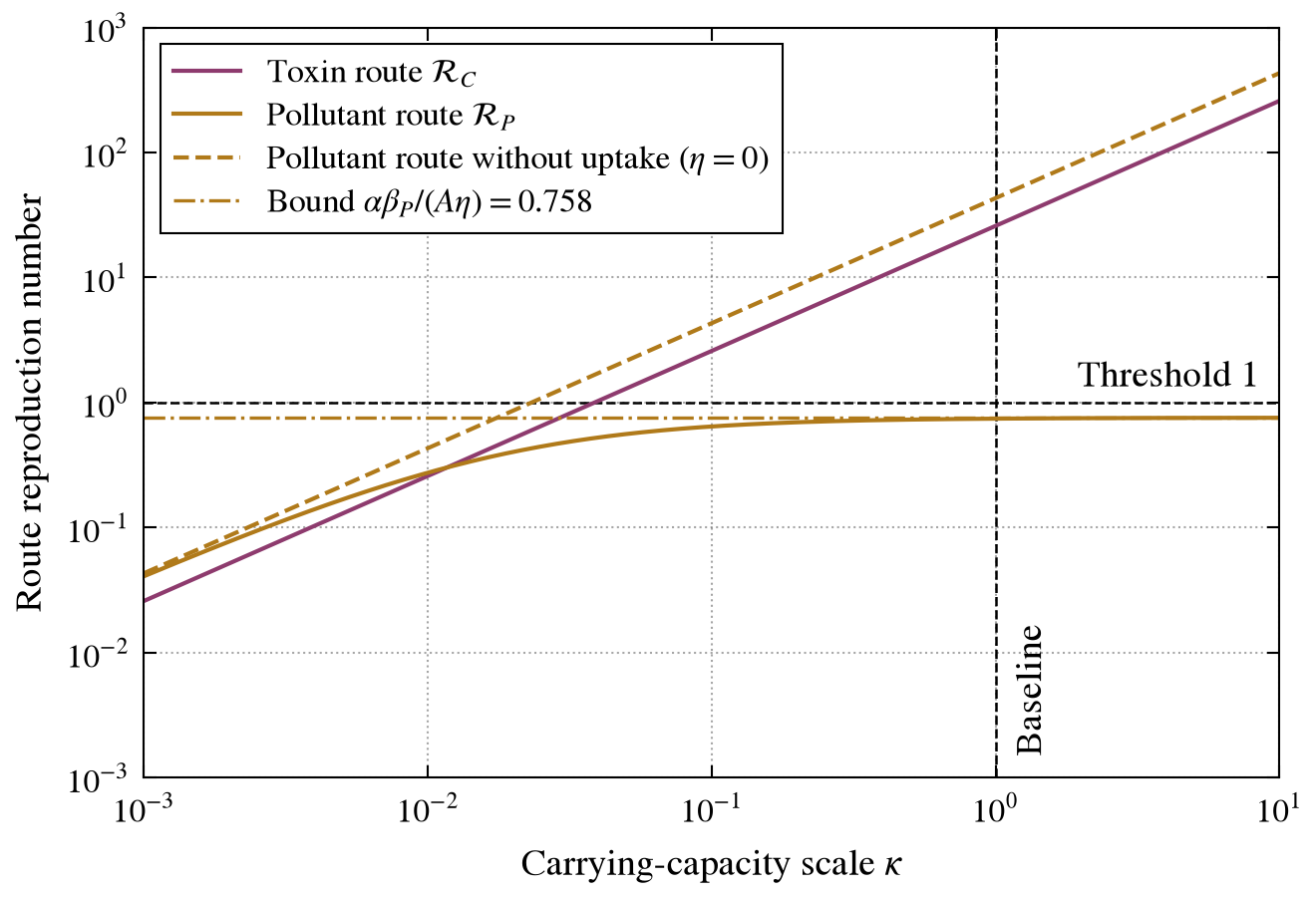}
  \caption{Route contributions to $\Rz$ as the carrying capacity is
    scaled by $\kappa$, with all dimensional rates fixed. With host
    uptake, $\mathcal R_P$ saturates below the bound
    $\alpha\beta_P/(A\eta)$ of Proposition~\ref{prop:coupling}. Without
    uptake, it grows in proportion to $\kappa$, as does $\mathcal R_C$}
  \label{fig:coupling}
\end{figure}

At the baseline parameters of Table~\ref{tab:nominal}, where $S_0$
corresponds to $s_0=1-\phi=0.95$, the degraders carry out
$\theta=0.983$ of the pollutant removal. Relative to the same model without uptake, host uptake lowers the
pollutant contribution by a factor of $1/(1-\theta)=58$, from
$\mathcal R_P^{(0)}=43.18$ to $\mathcal R_P=0.745$, which is within $2\%$
of the bound $b_P/\bigl((\bar\gamma+\bar\mu+\phi)\bar\eta\bigr)=0.758$.
Since this bound is below one, the pollutant route alone is below
threshold for every carrying capacity, with the other parameters fixed.
The toxin route crosses one at $3.9\%$ of the baseline carrying capacity
and exceeds the pollutant route above about $1.2\%$
(Figure~\ref{fig:coupling}, where $\kappa$ is the carrying capacity
relative to its baseline value). The dominance of the toxin route depends
on the assumed persistence of the toxin. At baseline, $\mathcal R_C<1$
would require $\phi_C>2.59$, a toxin half-life below about one quarter of a
growth time, and $\Rz<1$ would require $\phi_C>10.1$, whereas
$\phi_C=0.1$ gives a half-life of about 7 growth times.

\subsection{Sensitivity of the threshold}\label{sec:sensR0}

Since $\Rz$ is available in closed form, its sensitivity to each parameter
can be computed exactly. The normalized forward sensitivity index of
Chitnis et al.~\cite{chitnis-2008},
\begin{equation}\label{eq:sindex}
  \Upsilon^{\Rz}_q=\frac{\partial\Rz}{\partial q}\cdot\frac{q}{\Rz},
\end{equation}
measures the relative change in $\Rz$ per relative change in $q$.
Table~\ref{tab:threshold-sensitivity} gives the indices for all
parameters that enter $\Rz$, holding the others fixed. The growth rate
$r$ and the carrying capacity $K$ enter only through $S_0$, and the death
rate $\delta$ enters through both $S_0$ and $A$.

\begin{table}[!htbp]
  \centering\small
  \caption{Normalized sensitivities of $\Rz$ with respect to dimensional
    parameters, with $\theta$ as in \eqref{eq:theta}, and their values at
    the baseline of Table~\ref{tab:nominal}.}
  \label{tab:threshold-sensitivity}
  \begin{tabular}{@{}llr@{}}
    \toprule
    Parameter & Index & Baseline\\
    \midrule
    $\alpha,\beta_P$ & $\mathcal R_P/\Rz$ & $0.028$\\
    $y_C,\beta_C$ & $\mathcal R_C/\Rz$ & $0.972$\\
    $\delta_C$ & $-\mathcal R_C/\Rz$ & $-0.972$\\
    $\gamma$ & $-\gamma/A$ & $-0.182$\\
    $\mu$ & $\mathcal R_C/\Rz-\mu/A$ & $0.245$\\
    $\eta$ & $-\theta\,\mathcal R_P/\Rz$ & $-0.027$\\
    $\delta_P$ & $-(1-\theta)\,\mathcal R_P/\Rz$ & $-0.0005$\\
    $K$ & $(1-\theta)\,\mathcal R_P/\Rz+\mathcal R_C/\Rz$ & $0.973$\\
    $r$ & $\Upsilon^{\Rz}_K\,\delta/(r-\delta)$ & $0.051$\\
    $\delta$ & $-\Upsilon^{\Rz}_K\,\delta/(r-\delta)-\delta/A$ & $-0.142$\\
    \bottomrule
  \end{tabular}
\end{table}

Lysis removes intoxicated cells but also releases toxin. Differentiating
\eqref{eq:R0} gives
\begin{equation}\label{eq:dmu}
  \frac{\partial\Rz}{\partial\mu}
  =\frac{S_0}{A^2}
    \left[\frac{y_C\beta_C(\gamma+\delta)}{\delta_C}
          -\frac{\alpha\beta_P}{\eta S_0+\delta_P}\right].
\end{equation}
Unlike the other indices in Table~\ref{tab:threshold-sensitivity},
$\Upsilon^{\Rz}_\mu$ can be positive, zero, or negative, depending on the
balance between toxin production and the removal of intoxicated cells.
Lysis is thus analogous to virulence for a pathogen released at
host death \cite{anderson-may-1981}, shortening the infectious period
while increasing release. These dimensional sensitivities differ
from sensitivities to the independent dimensionless groups, because a
change in $\mu$ changes both $\bar\mu$ and $b_C$ under
\eqref{eq:groups}.

The indices depend only on dimensionless combinations of the parameters,
so they can be evaluated from Table~\ref{tab:nominal}. At baseline, a
$1\%$ increase in $\beta_C$ raises $\Rz$ by approximately $0.97\%$, and
the same increase in $\beta_P$ raises it by approximately $0.03\%$. The
index for the carrying capacity comes almost entirely from the toxin
route, as Proposition~\ref{prop:coupling} implies. At baseline, faster
lysis raises $\Rz$, because the additional
toxin outweighs the shorter intoxicated lifetime. Since the degraders
carry out most of the pollutant removal at the disease-free equilibrium
($\theta=0.983$), $\delta_P$ has little effect on $\Rz$.

\subsection{Equilibria and the endemic threshold}\label{sec:equilibria}

Setting the right-hand sides of \eqref{eq:model} to zero at $u_d\equiv0$, suppose
first that $I=0$. Then \eqref{eq:C} gives $C=0$, \eqref{eq:R} gives $R=0$,
\eqref{eq:P} gives $(\eta S+\delta_P)P=0$, so $P=0$, and \eqref{eq:S}
reduces to $S[r(1-S/K)-\delta]=0$. The two
equilibria without intoxication are
\begin{equation}\label{eq:E0E1}
  E_0=(0,0,0,0,0),\qquad E_1=(S_0,0,0,0,0),
\end{equation}
representing washout and a pollutant-free state with
surviving degraders. We call $E_1$ the disease-free equilibrium. Under
\eqref{eq:viability} $E_0$ is unstable
(Proposition~\ref{thm:washout-unstable}), so $E_1$ is the reference state.

Let $\lambda\coloneqq\bPC$ denote the exposure rate at an equilibrium.
At an endemic equilibrium, $I>0$ and \eqref{eq:I} gives $\lambda S=AI>0$,
so $S>0$ and
\begin{equation}\label{eq:lambda}
  \lambda=\beta_PP+\beta_CC>0.
\end{equation}
The equilibrium equations for $I$, $R$, $C$, and $P$ then give
\begin{equation}\label{eq:eqchain}
  I=\frac{\lambda S}{A},\qquad
  R=\frac{\gamma\lambda S}{A\delta},\qquad
  C=\frac{y_C\mu\lambda S}{A\delta_C},\qquad
  P=\frac{\alpha\lambda S}{A\bigl(\eta(S+R)+\delta_P\bigr)}.
\end{equation}
Dividing \eqref{eq:S} by $S>0$ gives $r(1-N/K)-\lambda-\delta=0$, so
$N=K(r-\delta-\lambda)/r$, and positivity of $N$ requires
$0<\lambda<r-\delta$. Combining this with
$N=S\bigl[1+\lambda(\delta+\gamma)/(A\delta)\bigr]$ from
\eqref{eq:eqchain} determines $S$ as a function of $\lambda$:
\begin{equation}\label{eq:Slam}
  S(\lambda)=\frac{K(r-\delta-\lambda)}
    {r\bigl[1+\lambda(\delta+\gamma)/(A\delta)\bigr]},
  \qquad 0<\lambda<r-\delta .
\end{equation}
For $0<\lambda<r-\delta$, equations \eqref{eq:eqchain} and
\eqref{eq:Slam} determine positive values of all five compartments.
They define an equilibrium if and only if
$\lambda=\beta_PP(\lambda)+\beta_CC(\lambda)$.
Substitution gives
\[
 \beta_PP(\lambda)+\beta_CC(\lambda)=\lambda G(\lambda),
\]
where
\begin{equation}\label{eq:G}
 G(\lambda)=\frac{S(\lambda)}A
 \left[\frac{\alpha\beta_P}{\eta(S(\lambda)+R(\lambda))+\delta_P}
       +\frac{y_C\mu\beta_C}{\delta_C}\right],\qquad
 R(\lambda)=\frac{\gamma\lambda S(\lambda)}{A\delta}.
\end{equation}
Since $\lambda>0$, the required condition is $G(\lambda)=1$.
Each root determines exactly one endemic equilibrium.
Since $S(0)=S_0$ and $R(0)=0$, the formula \eqref{eq:G} extends
continuously to $\lambda=0$ with $G(0)=\Rz$. In the pollutant term of
$G$, the removal rate $\eta(S(\lambda)+R(\lambda))+\delta_P$ is
evaluated at the endemic state, so the effect of host uptake described
in Section~\ref{sec:coupling} persists away from $E_1$.

\begin{theorem}[Existence and uniqueness of the endemic equilibrium]\label{thm:endemic}
Assume \eqref{eq:viability}. Then $G$ is continuous and strictly
decreasing on $[0,r-\delta)$, with $G(0)=\Rz$ and
$\lim_{\lambda\to(r-\delta)^-}G(\lambda)=0$.
Consequently \eqref{eq:model} has a unique endemic
equilibrium $E^\ast$, with all components positive, if and only if $\Rz>1$, and
none when $\Rz\le1$.
\end{theorem}

\begin{proof}
By \eqref{eq:Slam}, $S(\lambda)$ is positive, continuous, and strictly
decreasing on $[0,r-\delta)$, with $S(0)=S_0$ and
$S(\lambda)\to0$ as $\lambda\to(r-\delta)^-$.
Rewrite $G$ as
\[
 G(\lambda)=
 \frac{\alpha\beta_P/A}
 {\eta[1+\gamma\lambda/(A\delta)]+\delta_P/S(\lambda)}
 +\frac{y_C\mu\beta_C}{A\delta_C}S(\lambda).
\]
The denominator of the first term is positive and strictly increasing,
and the second term is a positive multiple of $S(\lambda)$. Thus $G$ is continuous and
strictly decreasing. Substitution at zero gives $G(0)=\Rz$, and
\[
 0<G(\lambda)\le\frac{S(\lambda)}A
 \left(\frac{\alpha\beta_P}{\delta_P}
       +\frac{y_C\mu\beta_C}{\delta_C}\right)\longrightarrow0
\]
as $\lambda\to(r-\delta)^-$.

Using strict monotonicity, the Intermediate Value Theorem gives exactly
one root of $G(\lambda)=1$ if $\Rz>1$. If $\Rz\le1$, strict monotonicity
and $G(0)=\Rz$ give $G(\lambda)<1$ for $\lambda>0$, so no root exists.
\end{proof}

Theorem~\ref{thm:endemic} also describes how the endemic equilibrium
appears as $\Rz$ crosses one. Take the toxicity scale $\beta_0$ of
\eqref{eq:beta} as the bifurcation parameter. Since $G$ is linear in
$(\beta_P,\beta_C)$, and $S(\lambda)$ and $R(\lambda)$ are parameterized
by $\lambda$ and do not involve $\beta_0$, we have
$G(\lambda)=\beta_0g(\lambda)$, where $g$ is continuous, strictly
decreasing, and independent of $\beta_0$. The root $\lambda^\ast$ of
$\beta_0g(\lambda^\ast)=1$ therefore increases continuously from zero as
$\Rz$ increases through one. The endemic branch thus emerges from $E_1$
at $\Rz=1$ and exists only for $\Rz>1$. No endemic equilibrium coexists
with $E_1$ when $\Rz<1$, so the backward bifurcation described in
\cite{castillo-chavez-song-2004} cannot occur in \eqref{eq:model}.

\subsection{Stability}\label{sec:stability}

The reproduction number determines local stability of the disease-free
equilibrium. For global convergence, we use scalar comparison to bound the
limiting intoxicated biomass and contaminant concentrations.

\begin{theorem}[Local stability of the disease-free equilibrium]\label{thm:localDFE}
Assume \eqref{eq:viability}. The disease-free equilibrium $E_1$ is locally
asymptotically stable if $\Rz<1$ and unstable if $\Rz>1$.
\end{theorem}

\begin{proof}
At $E_1$, the Jacobian in the order $(S,I,R,P,C)$ is
\begin{equation}\label{eq:JDFE}
  \mathcal J(E_1)=\begin{pmatrix}
    \delta-r & \delta-r & \delta-r & -\beta_PS_0 & -\beta_CS_0\\
    0 & -A & 0 & \beta_PS_0 & \beta_CS_0\\
    0 & \gamma & -\delta & 0 & 0\\
    0 & \alpha & 0 & -(\eta S_0+\delta_P) & 0\\
    0 & y_C\mu & 0 & 0 & -\delta_C
  \end{pmatrix}.
\end{equation}
Reordering its rows and columns from $(S,I,R,P,C)$ to $(I,P,C,R,S)$ gives
\[
 \widehat{\mathcal J}(E_1)=\left(\begin{array}{ccc|c|c}
 -A&\beta_PS_0&\beta_CS_0&0&0\\
 \alpha&-(\eta S_0+\delta_P)&0&0&0\\
 y_C\mu&0&-\delta_C&0&0\\ \hline
 \gamma&0&0&-\delta&0\\ \hline
 \delta-r&-\beta_PS_0&-\beta_CS_0&\delta-r&\delta-r
 \end{array}\right).
\]
This matrix is block lower triangular, with diagonal blocks $F-V$,
$-\delta$, and $\delta-r$.
The characteristic equation is
\[
 \det(\xi I_5-\mathcal J(E_1))
 =\det(\xi I_3-(F-V))(\xi+\delta)(\xi+r-\delta)=0,
\]
where $I_k$ is the $k\times k$ identity matrix.
Reordering preserves eigenvalues, so
\[
 \sigma(\mathcal J(E_1))=\sigma(F-V)\cup\{-\delta,\delta-r\}.
\]
The two scalar eigenvalues are negative. Also, $F\ge0$ and $V$ is a
nonsingular $M$-matrix, since it is triangular with positive diagonal
and nonpositive off-diagonal entries. The criterion in the proof of
Theorem~2 of van den Driessche and Watmough~\cite{vandendriessche-watmough-2002}
gives negative real parts for all eigenvalues of $F-V$ when $\Rz<1$, and
a positive real part for an eigenvalue when $\Rz>1$.

Local asymptotic stability for $\Rz<1$ and instability for $\Rz>1$ then
follow from the linearization results in
\cite[Section~2.9, Theorems~1--2]{perko-2001}.
\end{proof}

\begin{proposition}[Instability of the washout equilibrium]\label{thm:washout-unstable}
Assume \eqref{eq:viability}. The washout equilibrium $E_0$ is unstable.
\end{proposition}

\begin{proof}
For initial data $(S(0),0,0,0,0)$ with $0<S(0)<S_0/2$, the solution satisfies
$I=R=P=C=0$ and
\[
 \frac{\dd S}{\dd t}=(r-\delta)S-\frac rK S^2.
\]
Since $r>\delta$, $S(t)\to S_0$, so $S(t)>S_0/2$ for all sufficiently large $t$.
As $S(0)>0$ can be arbitrarily small, $E_0$ is unstable.
\end{proof}

For global convergence, we use scalar comparison and the asymptotic bound
on $S$ from Theorem~\ref{thm:bdd}.
Dropping the nonpositive biological removal term from the pollutant
equation gives the sufficient threshold
\begin{equation}\label{eq:R0tilde}
  \widetilde{\mathcal R}_0
   \coloneqq\frac{S_0}{A}\left(\frac{\alpha\beta_P}{\delta_P}
     +\frac{y_C\mu\beta_C}{\delta_C}\right)
   =\mathcal R_P^{(0)}+\mathcal R_C\ \ge\ \Rz .
\end{equation}
By \eqref{eq:theta}, $\widetilde{\mathcal R}_0$ is the basic reproduction
number of the same model without host uptake ($\eta=0$).

\begin{theorem}[Global stability of the disease-free equilibrium]\label{thm:globalDFE}
Assume \eqref{eq:viability} and $\widetilde{\mathcal R}_0<1$. Every solution
with $\mathbf x(0)\in\Rp^5$ and $S(0)>0$ converges to $E_1$. Solutions with
$S(0)=0$ converge to $E_0$.
\end{theorem}

\begin{proof}
Scalar differential-inequality comparison
\cite[Section~3.1, proof of Theorem~3.2]{hirsch-smith-2006} gives
\[
 \frac{\dd x}{\dd t}+ax\le b(t),\quad a>0
 \quad\Longrightarrow\quad
 \limsup x\le\frac{\limsup b}{a}
\]
for bounded nonnegative $x$ and bounded $b$, by comparison with the
constant forcing $\limsup b+\varepsilon$ for sufficiently large $t$ and
letting $\varepsilon\to0^+$.

Let
 $\overline I=\limsup I$, $\overline P=\limsup P$, and
$\overline C=\limsup C$. These are finite by Theorem~\ref{thm:bdd}.
Applying the scalar bound to the $I,P,C$ equations and using
$\limsup S\le S_0$ gives
\[
 \overline I\le\frac{S_0}A(\beta_P\overline P+\beta_C\overline C),
 \qquad
 \overline P\le\frac\alpha{\delta_P}\overline I,
 \qquad
 \overline C\le\frac{y_C\mu}{\delta_C}\overline I.
\]
Substitution yields $0\le\overline I\le\widetilde{\mathcal R}_0\overline I$.
Since $\widetilde{\mathcal R}_0<1$, all three limit superiors are zero,
and nonnegativity gives $I,P,C\to0$.
The same bound applied to $\dd R/\dd t+\delta R=\gamma I$ gives $R\to0$.

For $S(0)>0$, we have $S(t)>0$ and
\[
  \frac{\dd S}{\dd t}=S\left[\ell(t)-\frac rK S\right],\qquad
 \ell(t)=r-\delta-\frac rK(I+R)-\beta(P,C)\longrightarrow r-\delta.
\]
For every $0<\varepsilon<r-\delta$, eventually
$r-\delta-\varepsilon\le \ell(t)\le r-\delta+\varepsilon$.
Logistic comparison
\cite[Section~3.1, Theorem~3.2 and its proof]{hirsch-smith-2006} gives
\[
 \frac{K(r-\delta-\varepsilon)}r\le\liminf S
 \le\limsup S\le\frac{K(r-\delta+\varepsilon)}r.
\]
Letting $\varepsilon\to0^+$ yields $S\to S_0$.
If $S(0)=0$, invariance gives $S\equiv0$, so the solution converges to $E_0$.
\end{proof}

\begin{remark}[The gap between the two thresholds]\label{rem:gap}
For $\Rz<1\le\widetilde{\mathcal R}_0$, Theorems~\ref{thm:localDFE}
and~\ref{thm:endemic} establish local asymptotic stability of $E_1$ and
nonexistence of an endemic equilibrium. These results do not establish
global convergence to $E_1$. The gap is a consequence of the coupling.
The comparison argument omits host uptake, because retaining it would
require a positive lower bound on the biomass $S+R$ that holds along every
trajectory. At baseline the gap is large, with
$\widetilde{\mathcal R}_0=69.09$ and $\Rz=26.65$.
\end{remark}

\subsection{The controlled reproduction number}\label{sec:Ru}

At a disease-free equilibrium with constant dose $u_d\ge0$,
$I=P=C=0$ and $R=u_dS/\delta$. Substitution into the $S$ equation gives
\begin{equation}\label{eq:S0u}
 S_{u_d}=\frac{K\delta(r-\delta-u_d)}{r(\delta+u_d)},\qquad
 E_{u_d}=\left(S_{u_d},0,\frac{u_dS_{u_d}}\delta,0,0\right).
\end{equation}
This equilibrium has positive biomass if and only if $0\le u_d<r-\delta$.
Its pollutant removal rate is
\[
 \Gamma_u=\eta S_{u_d}(1+u_d/\delta)+\delta_P
     =\frac{\eta K(r-\delta-u_d)}r+\delta_P.
\]
Repeating the next-generation calculation of Section~\ref{sec:R0} at
$E_{u_d}$, with $S_0$ replaced by $S_{u_d}$ and $\eta S_0+\delta_P$ by
$\Gamma_u$, gives
\begin{equation}\label{eq:Ru}
 \Ru=\frac{\alpha\beta_P}{A}\frac{S_{u_d}}{\Gamma_u}
      +\frac{y_C\mu\beta_C}{A\delta_C}S_{u_d}.
\end{equation}
Since
\[
 \frac{\dd S_{u_d}}{\dd u_d}=-\frac{K\delta}{(\delta+u_d)^2}<0,
\]
the quotient rule yields
\begin{equation}\label{eq:Ru-derivative}
 \frac{\dd\Ru}{\dd u_d}
 =\frac{\alpha\beta_P}{A \Gamma_u^2}
  \left(\delta_P\frac{\dd S_{u_d}}{\dd u_d}
             -\frac{\eta S_{u_d}^2}{\delta}\right)
  +\frac{y_C\mu\beta_C}{A\delta_C}
       \frac{\dd S_{u_d}}{\dd u_d}<0.
\end{equation}
Thus $\Ru$ decreases strictly from $\Rz$ and tends to zero as
$u_d\to r-\delta$.
If $\Rz>1$, continuity gives a unique dose $u_{d,\mathrm{crit}}$ at which
$\Ru=1$. Within the admissible interval,
$\Ru>1$ below this dose and $\Ru<1$ above it. As in the proof of
Theorem~\ref{thm:localDFE}, the Jacobian at $E_{u_d}$ is block triangular.
Its $(S,R)$ block has trace $-rS_{u_d}/K-\delta<0$ and determinant
$rS_{u_d}(\delta+u_d)/K>0$, so $E_{u_d}$ is locally asymptotically stable
if $\Ru<1$ and unstable if $\Ru>1$. In the dimensionless model of
Section~\ref{sec:dose}, $\Ru$ is the same number with $u=u_d/r$.

The dose acts like vaccination, with two differences. First, protected
cells continue to remove pollutant, so the removal rate $\Gamma_u$ includes the
resistant biomass. Second, protected cells do not reproduce, so
the dose also lowers the total degrader biomass, and no positive-biomass
disease-free equilibrium exists for $u_d\ge r-\delta$. This second
difference depends on resistant cells not dividing at all. If they grew
logistically at a fraction $\zeta$ of the susceptible rate, then for
large doses the resistant biomass would approach
$K\bigl(1-\delta/(\zeta r)\bigr)$, which is positive whenever
$\zeta r>\delta$.

\section{Numerical simulations}\label{sec:numerics}

We simulate \eqref{eq:nondim} from the initial state $x_0$ and with the
baseline parameters of Table~\ref{tab:nominal}. The initial state is an
inoculum at $20\%$ of the carrying capacity in water that contains
pollutant at the release scale $P_0$ and no toxin.

\subsection{Numerical methods}\label{sec:code}

Forward simulations use the LSODA solver of ODEPACK through SciPy~1.18
\cite{virtanen-2020,hindmarsh-1983} on $\tau\in[0,200]$, with relative
and absolute tolerances $10^{-11}$ and $10^{-12}$.
When $s$ falls to $10^{-9}$, we set it to zero and continue integration
in the invariant set $s=0$. At baseline, $s$ stays above $7\times10^{-6}$
for $\tau\in[0,1200]$, so the oscillations never reach this threshold. A
threshold above about $3\times10^{-5}$, the depth of the first trough at
$\tau=16.7$, would remove the degraders in that trough, so the oscillations of Section~\ref{sec:baseline} persist only if the
population is large enough for its troughs to stay above the extinction
level. The rule prevents recovery from biologically meaningless biomass
levels, the so-called atto-fox problem \cite{mollison-1991,borrelli-coleman-2009}.
For a carrying capacity of $10^8$--$10^9$ cells per mL, the threshold
corresponds to about 0.1--1 cell per mL. The ablation runs of
Section~\ref{sec:ablation} stay above the threshold, and
the fits of Section~\ref{sec:ident} use SciPy's explicit Runge--Kutta
solver with relative tolerance $10^{-8}$.
The Python and Julia code for all computations is available at
\url{https://github.com/arnavkrishnan/mbe-2026-code} and archived at
\url{https://doi.org/10.5281/zenodo.24664795}.

\subsection{Untreated dynamics and toxicity}\label{sec:baseline}\label{sec:beta}

\begin{figure}[!htbp]
  \centering
  \includegraphics[width=\textwidth]{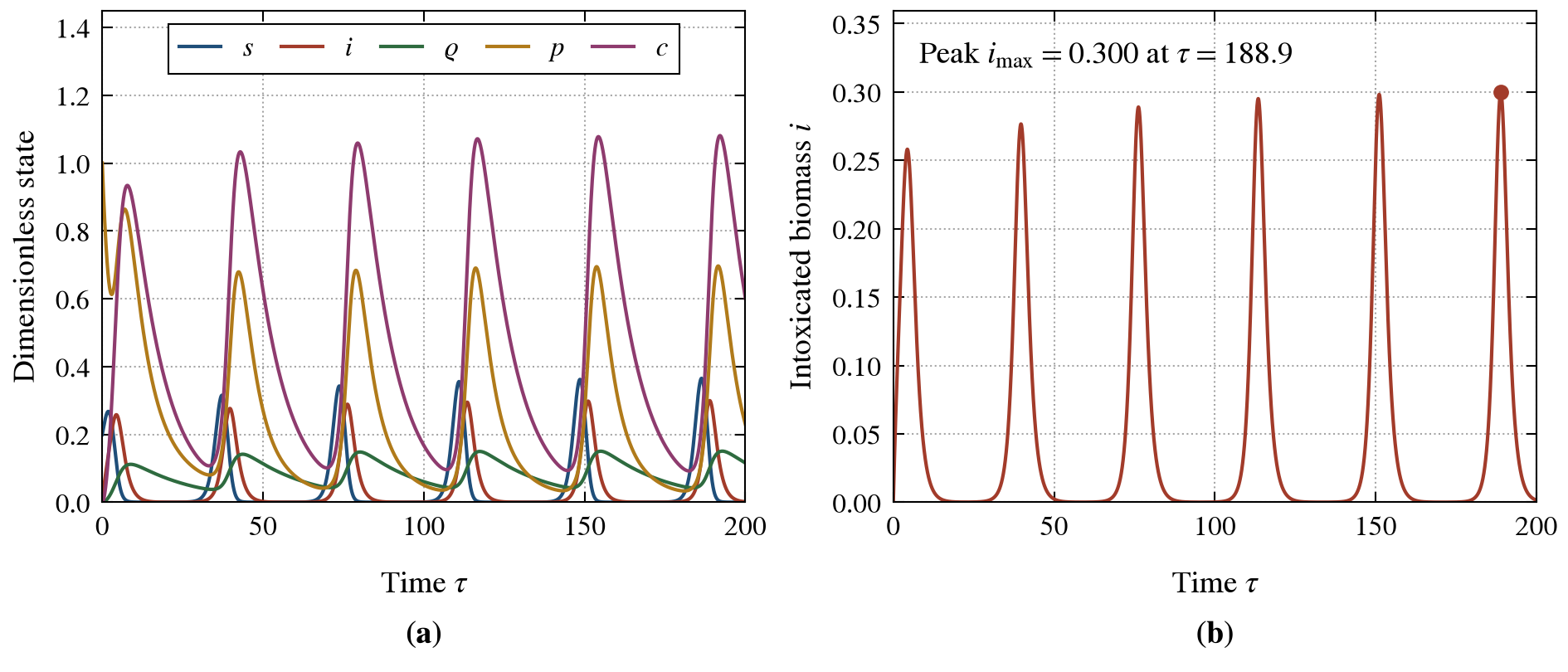}
  \caption{Untreated baseline trajectory on $\tau\in[0,200]$. (a) All five
    states. (b) Intoxicated biomass. The intoxicated biomass and the toxin
    concentration peak repeatedly}
  \label{fig:baseline}
\end{figure}

At baseline parameters,
\begin{equation}\label{eq:R0baseline}
  \mathcal R_P=0.745,\qquad
  \mathcal R_C=25.909,\qquad
  \Rz=26.654.
\end{equation}
The toxin contribution accounts for about $97\%$ of $\Rz$. Since $\Rz>1$, the disease-free
equilibrium is unstable by Theorem~\ref{thm:localDFE}. The untreated
solution oscillates (Figure~\ref{fig:baseline}(a)). Integrated to
$\tau=1200$, it approaches a periodic orbit around the unstable endemic
equilibrium. After $\tau=600$, successive
peaks of $i$ are $37.99$ time units apart and their heights differ by less
than $10^{-6}$.

\begin{figure}[!htbp]
  \centering
  \includegraphics[width=\textwidth]{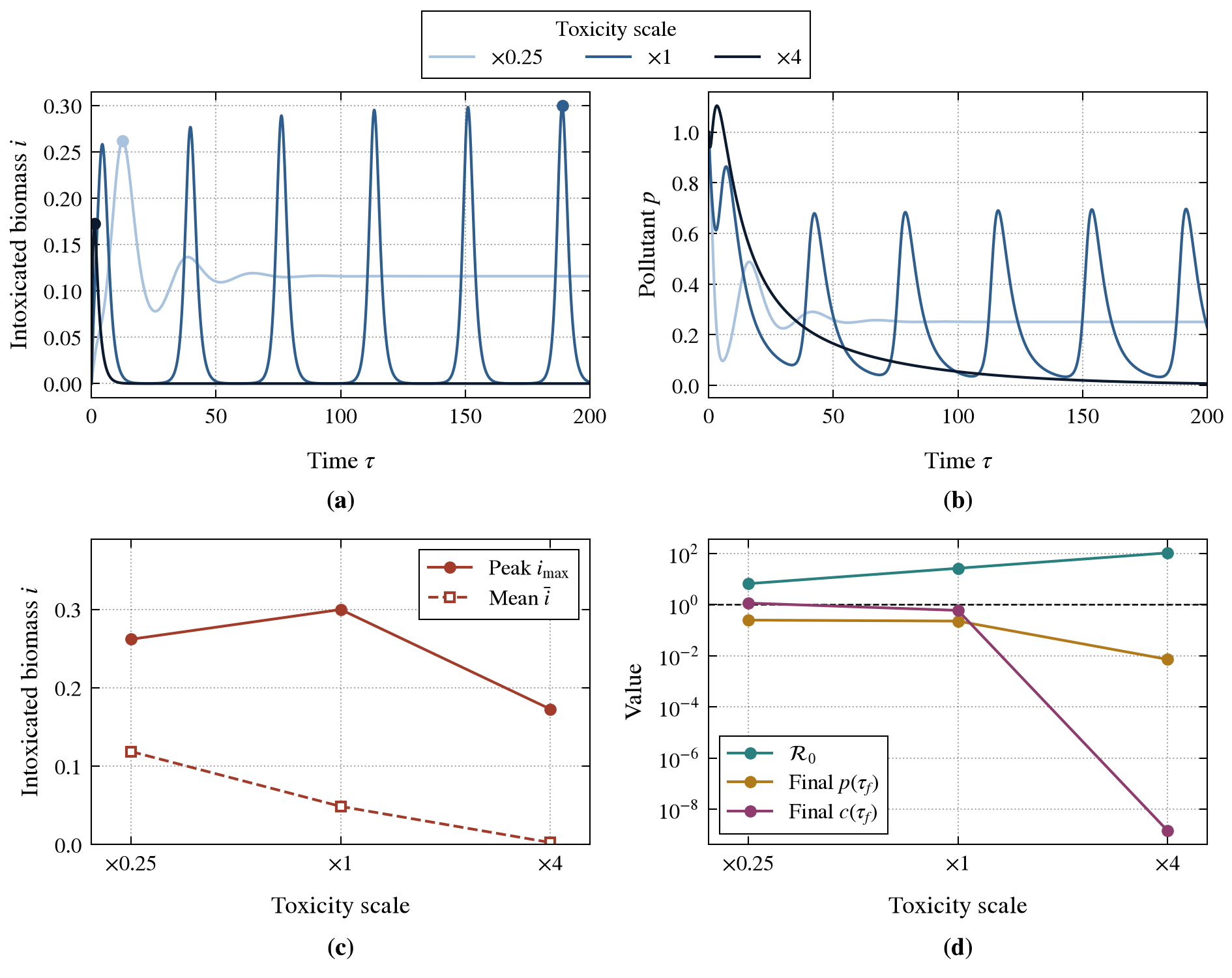}
  \caption{Toxicity scales $0.25$, $1$, and $4$, with no dosing.
    (a) Intoxicated biomass. (b) Pollutant concentration. (c) Peak and mean
    intoxicated biomass. (d) Reproduction number and terminal contaminant
    concentrations}
  \label{fig:beta}
\end{figure}

To vary overall toxicity, we multiply both $b_P$ and $b_C$ by the same
factor, equivalent to scaling $\beta_0$. At one-quarter of baseline
toxicity, the solution approaches an endemic equilibrium. At baseline
toxicity, it oscillates. At four times baseline toxicity, $s$ falls to the
extinction threshold at $\tau=6.6$ (Figure~\ref{fig:beta}), a time that
depends on the threshold value. The intoxication peak is lower than at
baseline, which is consistent with the rapid loss of susceptible biomass.
Once the susceptible cells are lost, pollutant is removed by the
declining resistant biomass and by abiotic decay.

\begin{figure}[!htbp]
  \centering
  \includegraphics[width=0.70\textwidth]{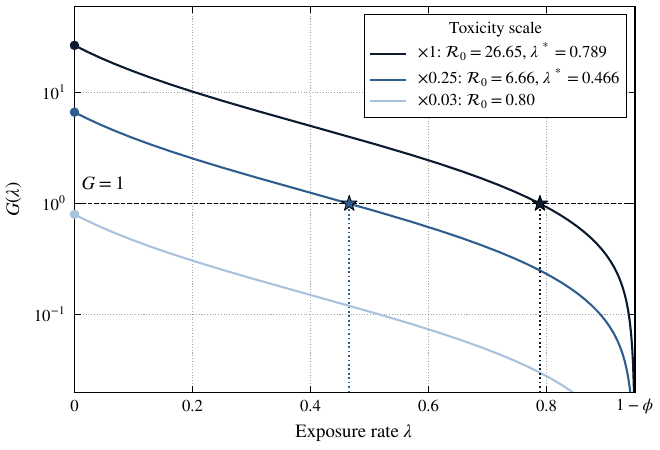}
  \caption{$G$ from \eqref{eq:G} at toxicity scales $1$, $0.25$, and $0.03$.
    The curves for $1$ and $0.25$ cross $G=1$, giving the endemic equilibria
    in Table~\ref{tab:endemic}. The curve for $0.03$ does not cross $G=1$.}
  \label{fig:Gclosure}
\end{figure}

Table~\ref{tab:endemic} gives the endemic equilibria obtained from
$G(\lambda)=1$, and Figure~\ref{fig:Gclosure} shows the corresponding
curves. The eigenvalues $\nu$ of the Jacobian at $E^\ast$ show that the
quarter-toxicity equilibrium is locally asymptotically stable and the
baseline equilibrium is unstable. At toxicity scale $0.03$, $\Rz<1$ and no
endemic equilibrium exists.

\begin{table}[!htbp]
  \centering\small
  \caption{Endemic equilibria from $G(\lambda)=1$, with the largest real
    part of the eigenvalues $\nu$ of the Jacobian at $E^\ast$.}
  \label{tab:endemic}
  \begin{tabular}{@{}lrrrrrrrl@{}}
    \toprule
    Toxicity scale & $\Rz$ & $\lambda^\ast$ & $s^\ast$ & $i^\ast$ & $\varrho^\ast$
      & $p^\ast$ & $c^\ast$ & $\max\Re(\nu)$\\
    \midrule
    0.25 & 6.66  & 0.466 & 0.137 & 0.116 & 0.232 & 0.251 & 1.16
      & $-0.0595$\\
    1    & 26.65 & 0.789 & 0.0304 & 0.0436 & 0.0871 & 0.271 & 0.436
      & $+0.0177$\\
    \bottomrule
  \end{tabular}
\end{table}

\subsection{Constant dosing}\label{sec:dose}

For a constant dimensionless dose $u$, the positive-biomass disease-free
equilibrium and controlled reproduction number are
\begin{equation}\label{eq:Runondim}
\begin{aligned}
  s_0&=\frac{\phi(1-\phi-u)}{\phi+u}, & \varrho_0&=\frac{us_0}{\phi},\\
  \Ru&=\frac{s_0}{\bar\gamma+\bar\mu+\phi}
    \left(\frac{b_P}{\bar\eta(s_0+\varrho_0)+\phi_P}+\frac{b_C}{\phi_C}\right),
\end{aligned}
\end{equation}
for $0\le u<1-\phi$. With the baseline parameters, $\Ru=1$ at
$u=0.542$ and $\Ru<1$ for $0.542<u<0.95$. Since $\phi=0.05$, the
positive-biomass disease-free equilibrium does not exist for $u\ge0.95$.

\begin{figure}[!htbp]
  \centering
  \includegraphics[width=\textwidth]{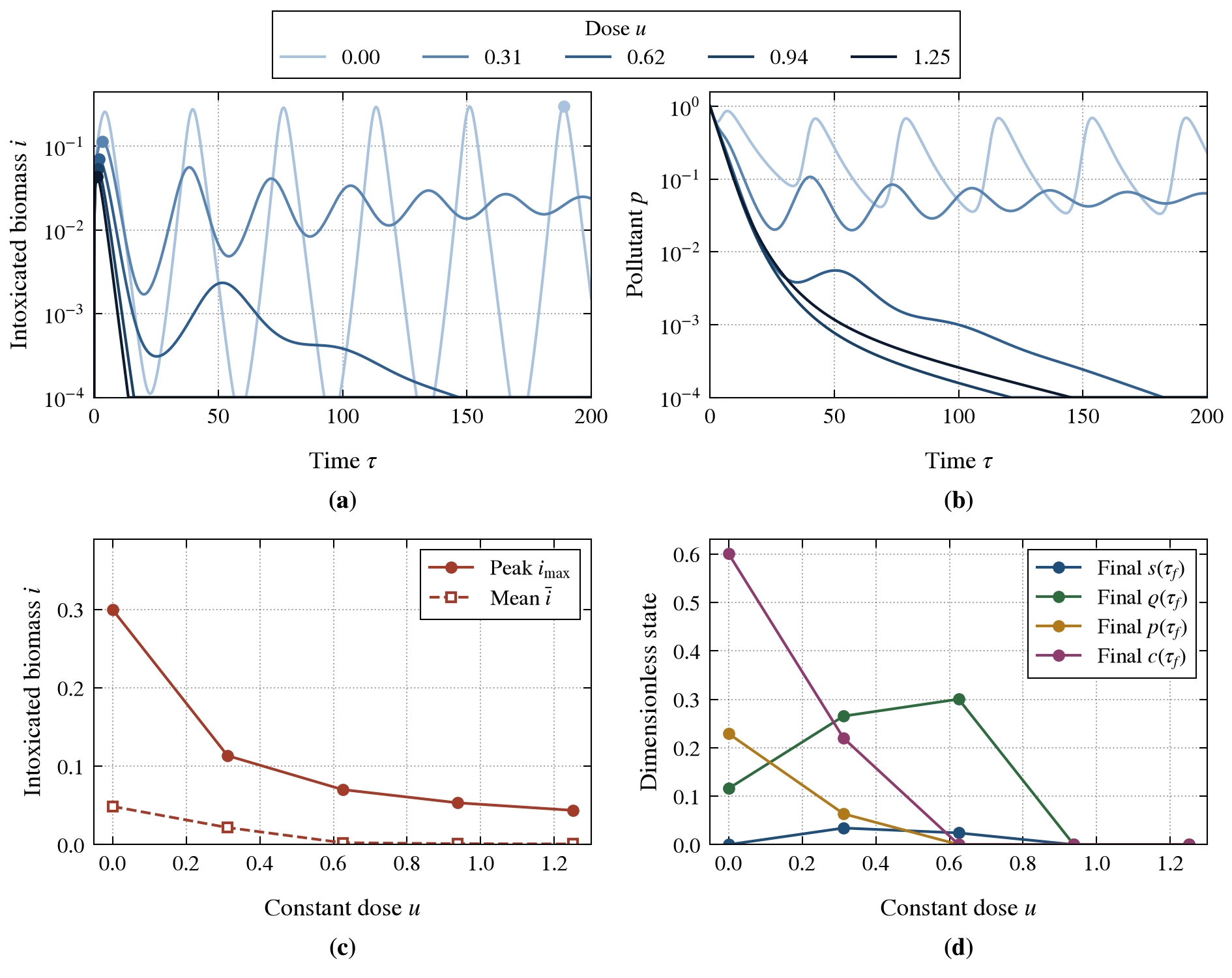}
  \caption{Constant dosing at baseline toxicity. (a) Intoxicated biomass
    and (b) pollutant concentration, on logarithmic scales. (c) Peak and
    mean intoxicated biomass. (d) Terminal states}
  \label{fig:dose}
\end{figure}

Figure~\ref{fig:dose} compares constant doses at baseline toxicity.
At $u=0.3125$, $\Ru=2.50>1$ and the trajectory approaches a stable
endemic equilibrium, so this dose removes the oscillations without
reaching the threshold. At $u=0.625$,
$\Ru=0.71$ and both contaminant concentrations are close to zero by
$\tau=200$. Larger doses reduce intoxication further but also reduce
biomass. At $u=1.25$, $s$ reaches the extinction threshold at
$\tau=33.4$. This last dose exceeds the cap $u_{\max}=1$ used in
Section~\ref{sec:control}, which considers time-dependent dosing.

\subsection{Mechanism ablations}\label{sec:ablation}

We remove one mechanism at a time and compute the cumulative burden
$B=\int_0^{200}(i+p)\,\dd\tau$ (Table~\ref{tab:ablation}). This burden
differs from the objective function of Section~\ref{sec:control}.
Each case starts from the baseline initial state and from the same state
with $i(0)=10^{-6}$. When $b_P=0$, the unseeded state has $i=c=0$ and
remains in that invariant set. The seeded run tests the effect of toxin
feedback once intoxicated cells are present.

\begin{table}[!htbp]
  \centering\small
  \caption{Mechanism ablations with no dosing.}
  \label{tab:ablation}
  \begin{tabular}{@{}lrrrr@{}}
    \toprule
    Removed mechanism & $\Rz$ & $B$ ($i_0=0$) & $B$ ($i_0=10^{-6}$)
      & $B/B_{\mathrm{full}}$\\
    \midrule
    None                 & 26.65 & 62.00  & 62.00  & 1.00\\
    Pollutant toxicity   & 25.91 & 1.79   & 52.61  & 0.85\\
    Toxin toxicity       & 0.74  & 6.94   & 6.94   & 0.11\\
    Repair               & 32.58 & 193.60 & 193.60 & 3.12\\
    Biological removal   & 69.09 & 228.76 & 228.76 & 3.69\\
    \bottomrule
  \end{tabular}
\end{table}

Removing toxin toxicity leaves only the pollutant route, with
$\Rz=\mathcal R_P=0.745<1$. The burden falls to $11\%$ of the full-model
value, and the simulated solution approaches $E_1$ from both initial
states. Removing pollutant toxicity has a smaller effect when intoxicated
cells are seeded. From the unseeded state, intoxication can start only
through the pollutant route, while the toxin route accounts for most of
the subsequent burden. Setting $\eta=0$ removes
biological pollutant removal, so $\Rz$ becomes
$\widetilde{\mathcal R}_0=69.09$ of \eqref{eq:R0tilde}, and the burden
rises by a factor of $3.69$, the largest of any ablation. Removing repair
increases $B$ by a factor of $3.12$.

\section{Parameter sensitivity and identifiability}\label{sec:params}

\subsection{Global sensitivity}\label{sec:sobol}

\begin{figure}[!htbp]
  \centering
  \includegraphics[width=\textwidth]{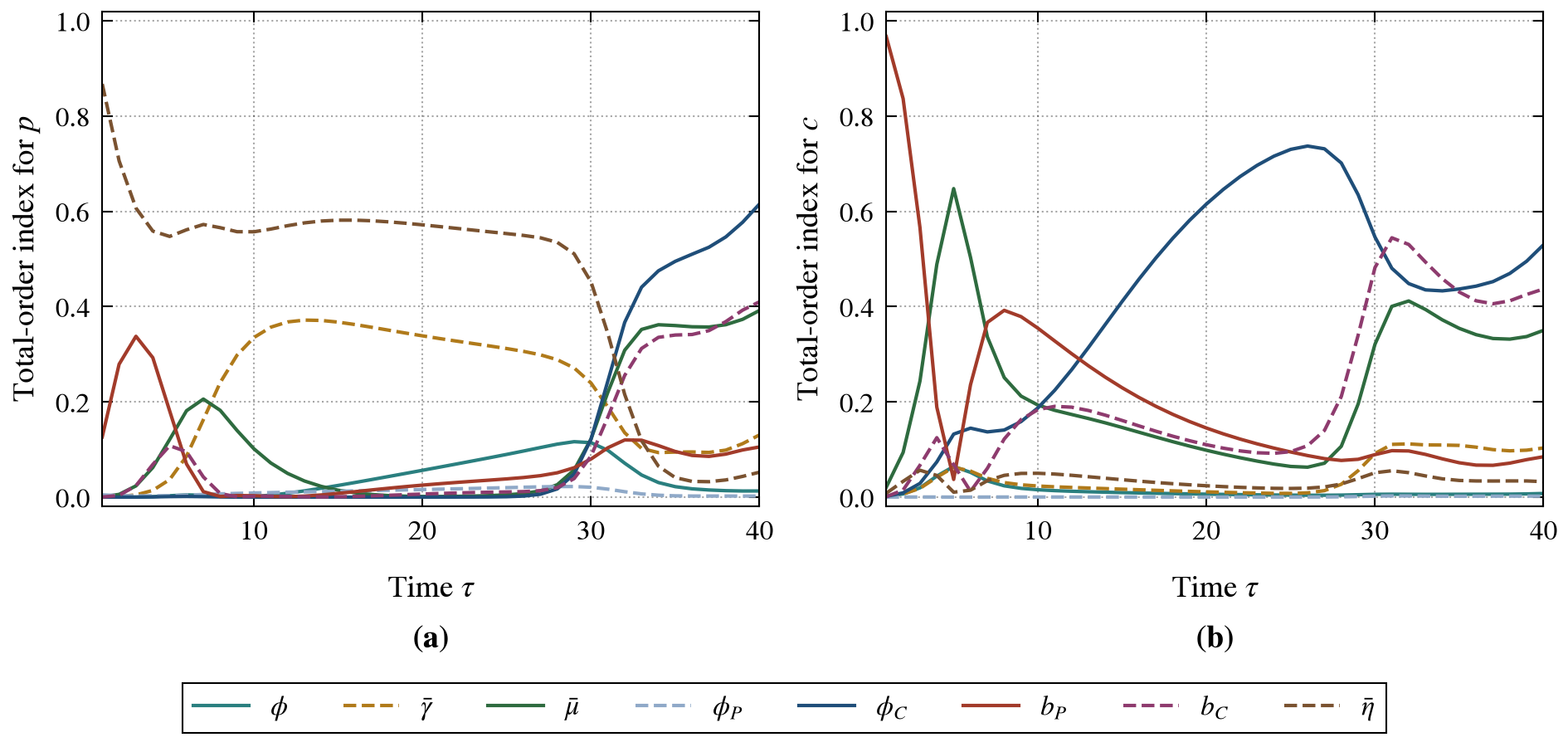}
  \caption{Total-order Sobol indices for (a) pollutant and (b) toxin
    concentration.
    Parameter importance changes over the untreated trajectory}
  \label{fig:sobol}
\end{figure}

We next compute total-order Sobol indices
\cite{sobol-2001,saltelli-2002} for pollutant and toxin concentrations
at each sampled time. An index measures the fraction of concentration
variance due to a parameter, including its interactions with the other
parameters. Using SALib \cite{herman-usher-2017}, we vary the eight
dimensionless parameters independently and uniformly over the
$\pm25\%$ ranges in Table~\ref{tab:nominal}. Saltelli's sampling
scheme \cite{saltelli-2002} with $2^{10}$ base samples gives
$2^{10}(2\cdot8+2)=18{,}432$ model evaluations. Figure~\ref{fig:sobol}
shows the results.

For pollutant concentration, biological removal has the largest index
early in the trajectory, followed by repair and then toxin-related
parameters. For toxin concentration, the largest index shifts from
$b_P$ to $\bar\mu$ and then to $\phi_C$.

\subsection{Identifiability and parameter recovery}\label{sec:ident}

A model is globally structurally identifiable if continuous, noise-free
observations uniquely determine its parameters for generic parameter
and initial-state values \cite{miao-2011}.
For the untreated model with measured outputs $p(\tau)$ and
$c(\tau)$,
\texttt{Structural\-Identifiability.jl}~0.5.25
\cite{hong-2020,dong-2023} reports that all eight parameters are globally
structurally identifiable. The algorithm is randomized, and we used its
default probability of correctness, $0.99$. The initial state is treated
as unknown here, whereas the fits below assume a known initial state.

We also fit all eight parameters in 40 synthetic-data trials, using
observations of $p$ and $c$ at 81 equally spaced times on $[0,40]$ with
$5\%$ multiplicative Gaussian noise. The fits use unweighted bounded nonlinear least squares,
eight starting points from a Sobol sequence, known initial conditions, and bounds of
$\pm50\%$ about baseline. Table~\ref{tab:are} reports mean absolute
relative errors.

\begin{table}[!htbp]
  \centering\small
  \caption{Estimation over 40 trials: mean absolute relative error,
    median estimate relative to the true value, and number of trials that
    end at a bound.}
  \label{tab:are}
  \begin{tabular}{@{}lcccccccc@{}}
    \toprule
    Parameter & $\phi_C$ & $b_C$ & $\bar\eta$ & $b_P$ & $\bar\gamma$
      & $\bar\mu$ & $\phi$ & $\phi_P$\\
    \midrule
    Error (\%) & 1.2 & 1.7 & 4.1 & 4.3 & 5.4 & 6.3 & 12.4 & 44.4\\
    Median/true & 1.00 & 1.00 & 0.98 & 1.00 & 1.00 & 0.97 & 1.07 & 1.50\\
    At a bound & 0 & 0 & 0 & 0 & 0 & 0 & 0 & 30\\
    \bottomrule
  \end{tabular}
\end{table}

The mean relative error is below $7\%$ for six parameters, $12.4\%$ for
$\phi$, and $44.4\%$ for $\phi_P$. The estimate of $\phi_P$ ends at the
upper bound in 21 trials and at the lower bound in 9, and its median is at
the upper bound, so $\phi_P$ is not recovered. As is common, structural
identifiability does not imply practical identifiability here. The poor
recovery of $\phi_P$ is consistent with the coupling of
Section~\ref{sec:coupling}. While degrader biomass is
present, host uptake accounts for most of the pollutant removal, so abiotic
decay has little effect on the observed concentrations.

\section{Optimal dosing control}\label{sec:control}

\subsection{Control problem and necessary conditions}\label{sec:problem}\label{sec:pmp}

Optimal control of vaccination and treatment is standard in epidemic
models \cite{lenhart-workman-2007}. The problem here differs in two ways.
First, the treated hosts are themselves the remediating agents. The
protective transfer preserves their ability to degrade pollutant but
removes their ability to reproduce, so a dose that protects cells now also reduces the
biomass available later (Section~\ref{sec:Ru}). Second, the objective
penalizes the contaminants as well as intoxication, but the dose does not
remove contaminant directly. It acts on the contaminants by reducing the
number of intoxicated cells that release pollutant and toxin while
preserving biomass that removes pollutant.

We minimize a weighted sum of cumulative intoxicated biomass, pollutant,
toxin, and squared dose:
\begin{equation}\label{eq:Jdim}
  J[u_d]=\int_0^T\left(w_1I+w_2P+w_3C+\frac{w_4}{2}u_d^2\right)\dd t,
\end{equation}
where $w_1,w_2,w_3\ge0$, $w_4>0$, and
$0\le u_d(t)\le u_{d,\max}$. Under \eqref{eq:scales}, define
$a_1=w_1K$, $a_2=w_2P_0$, $a_3=w_3C_0$, $a_4=w_4r^2$, and
$\tau_f=rT$. The equivalent dimensionless problem is
\begin{equation}\label{eq:Jhat}
 \min_{0\le u\le u_{\max}}\widehat J[u]
 =\int_0^{\tau_f}\left(a_1i+a_2p+a_3c+\frac{a_4}{2}u^2\right)\dd\tau,
\end{equation}
subject to \eqref{eq:nondim}, with $\widehat J=rJ$.
We take $\tau_f=40$, about one period of the untreated oscillation, and
the coefficient values in
Table~\ref{tab:nominal}.
The bounds of Theorem~\ref{thm:bdd} remain valid under dosing, because
the dosing terms cancel in the equation for the total biomass and the
proof carries over unchanged. With the compact control interval, affine
dependence of the state equations on $u$, and convexity of the running
cost in $u$, these bounds give existence of an optimal control
\cite[Chap.~III, Thm.~4.1 and Cor.~4.1, pp.~68--69]{fleming-rishel-1975}.

Let $x=(s,i,\varrho,p,c)^\top$, $f(x,u)$ denote the right-hand side of
\eqref{eq:nondim}, and $L(x,u)$
the integrand in \eqref{eq:Jhat}. With costate vector
$\psi=(\psi_s,\psi_i,\psi_\varrho,\psi_p,\psi_c)^\top$,
the Hamiltonian is $H=L+\psi^\top f$. By Pontryagin's maximum principle
\cite{pontryagin-1962,lenhart-workman-2007}, an optimal control has
costates satisfying $\dd\psi/\dd\tau=-\partial H/\partial x$, that is,
\begin{equation}\label{eq:pmp}
\begin{aligned}
 \frac{\dd\psi_s}{\dd\tau}&=\psi_s\bigl(n+s+b(p,c)+\phi+u-1\bigr)
   -\psi_ib(p,c)-\psi_\varrho u+\bar\eta p\psi_p,\\
 \frac{\dd\psi_i}{\dd\tau}&=-a_1+s\psi_s
   +(\bar\gamma+\bar\mu+\phi)\psi_i-\bar\gamma\psi_\varrho
   -\psi_p-\psi_c,\\
 \frac{\dd\psi_\varrho}{\dd\tau}&=s\psi_s+\phi\psi_\varrho
   +\bar\eta p\psi_p,\\
 \frac{\dd\psi_p}{\dd\tau}&=-a_2+b_Ps(\psi_s-\psi_i)
   +\bigl(\bar\eta(s+\varrho)+\phi_P\bigr)\psi_p,\\
 \frac{\dd\psi_c}{\dd\tau}&=-a_3+b_Cs(\psi_s-\psi_i)
   +\phi_C\psi_c,
\end{aligned}
\qquad \psi(\tau_f)=0.
\end{equation}
The terminal condition follows from the free terminal state and absence
of a terminal penalty. Since
$\partial H/\partial u=a_4u-s(\psi_s-\psi_\varrho)$ and
$\partial^2H/\partial u^2=a_4>0$, minimizing $H$ on $[0,u_{\max}]$ gives
\begin{equation}\label{eq:ustar}
 u^\ast(\tau)=\min\left\{u_{\max},
   \max\left(0,\frac{s(\psi_s-\psi_\varrho)}{a_4}\right)\right\}.
\end{equation}

\subsection{Computed dosing schedule}\label{sec:fbsm}

We solve the optimality system with a forward-backward sweep
\cite{lenhart-workman-2007}, which integrates the states forward,
integrates the costates backward, and updates the dose using
\eqref{eq:ustar}. Starting from zero dosing, each update
retains $80\%$ of the previous control and uses $20\%$ of the new value.
Where this iteration does not converge, we use $5\%$ of the new value.
We use the classical fourth-order Runge--Kutta method on 801 nodes,
trapezoidal quadrature for the objective, and a
relative control-change tolerance of $10^{-6}$. The sweep converges in
71 iterations. The resulting control satisfies the necessary conditions
\eqref{eq:pmp}--\eqref{eq:ustar}. We have not verified sufficient
conditions, so it is a candidate for the optimum, which we compare below
with the best constant dose.

\begin{figure}[!htbp]
  \centering
  \includegraphics[width=\textwidth]{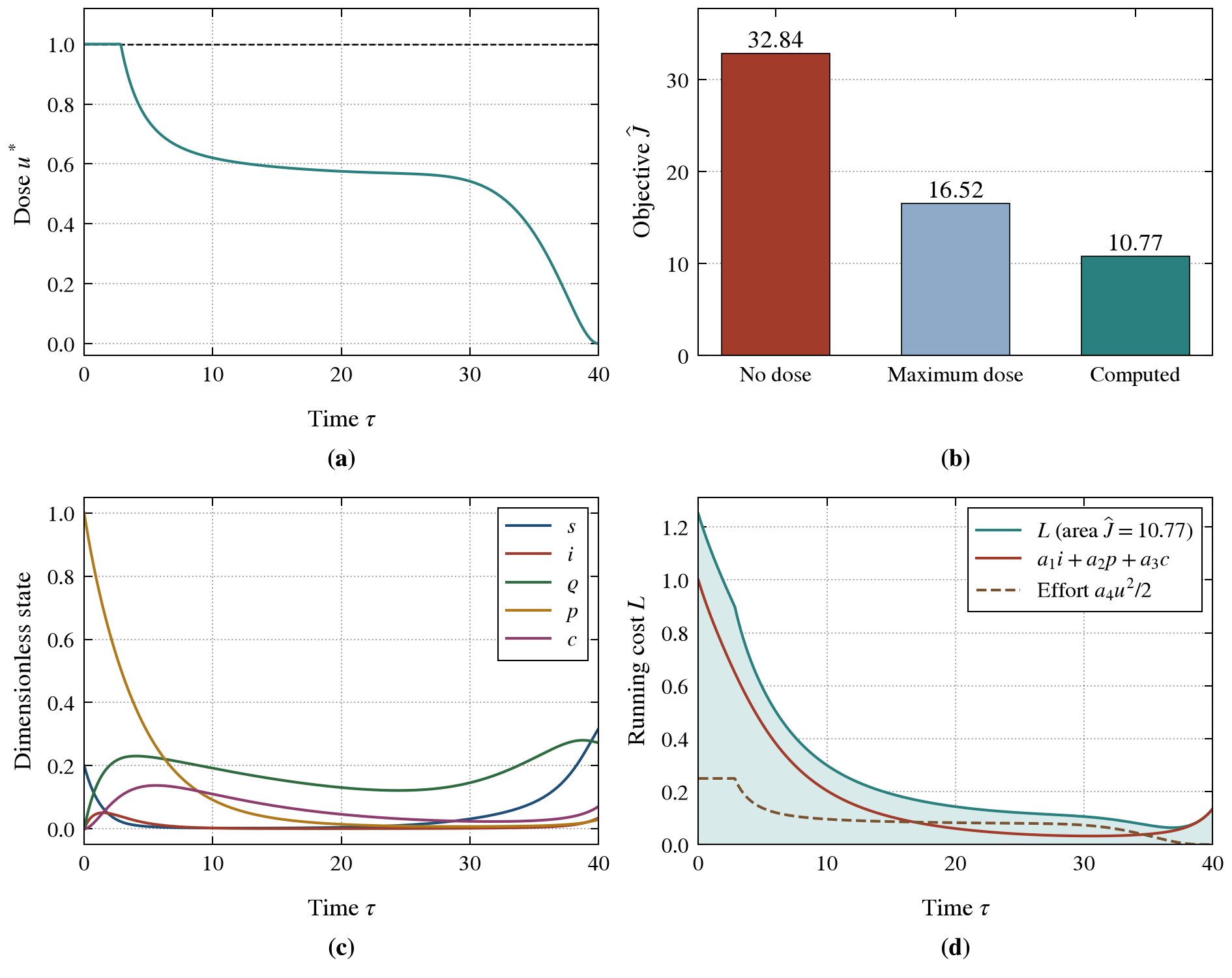}
  \caption{Computed dosing schedule for $a_4=0.5$ and $u_{\max}=1$.
    (a) Dose. (b) Objective without dosing, with constant maximum dosing,
    and with the computed schedule. (c) State trajectories. (d) Running
    cost}
  \label{fig:baseline2x2}
\end{figure}

The computed schedule gives $\widehat J=10.77$, compared with $32.84$
without dosing and $16.52$ under continuous maximum dosing. A
one-dimensional search gives the best constant dose as $u=0.613$, with
$\widehat J=12.66$, so the computed schedule lowers the objective by
$15.0\%$ relative to the best constant dose. The schedule doses at the cap
for a short initial period, holds a nearly constant intermediate dose,
and tapers to zero at the end of the horizon, where the terminal condition
$\psi(\tau_f)=0$ of \eqref{eq:pmp} and \eqref{eq:ustar} give
$u^\ast(\tau_f)=0$ (Figure~\ref{fig:baseline2x2}). This suggests that the
timing of the dose, and not only its total amount, contributes to the
reduction. The taper is an effect of the finite horizon. As dosing stops,
$s$, $\varrho$, $p$, and $c$ rise again toward the end of the horizon, and
the objective does not count the cost of this rebound after $\tau_f$.

\begin{figure}[!htbp]
  \centering
  \includegraphics[width=\textwidth]{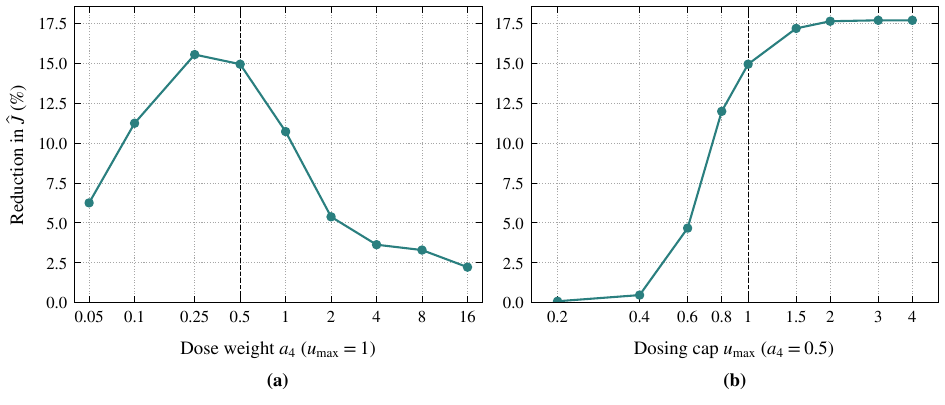}
  \caption{Reduction in $\widehat J$ of the computed schedule relative to
    the best constant dose under the same cap. (a) Varying the dose
    weight $a_4$ with $u_{\max}=1$. (b) Varying the cap $u_{\max}$ with
    $a_4=0.5$. Dashed lines mark the baseline of
    Figure~\ref{fig:baseline2x2}.}
  \label{fig:weightsweep}
\end{figure}

The weights in \eqref{eq:Jhat} are not derived from treatment costs, so
we repeat the computation for $a_4$ from $0.05$ to $16$ with
$u_{\max}=1$, and for $u_{\max}$ from $0.2$ to $4$ with $a_4=0.5$
(Figure~\ref{fig:weightsweep}). For each pair, the best constant dose is
recomputed under the same cap. The sweep with $20\%$ updates does not converge for $a_4\le0.25$,
$a_4=16$, or $u_{\max}=0.2$, so we use $5\%$ updates in these runs. All runs reach the
tolerance of $10^{-6}$. In every case the computed schedule has a lower
objective than the best constant dose, which serves as a check on the
computation, since constant doses are admissible controls. Across $a_4$,
the reduction ranges from $2.2\%$ at $a_4=16$, where dosing is expensive
and the best constant dose is only $0.088$, to $15.6\%$ at $a_4=0.25$.
Across $u_{\max}$, it is below $5\%$ for $u_{\max}\le0.6$, where the best
constant dose equals the cap, and rises to $17.7\%$ for $u_{\max}\ge3$,
where the cap no longer binds. The advantage of the schedule thus appears
to depend on the freedom to dose above the best constant level early in
the treatment, which is consistent with the initial period at the cap in
Figure~\ref{fig:baseline2x2}.

\section{Discussion}\label{sec:discussion}

Viewed as an epidemic model, \eqref{eq:model} describes a host population
infected through two environmental reservoirs, only one of which the
hosts consume. Because healthy and resistant degraders remove the
pollutant, the contribution of the pollutant route to $\Rz$ is bounded.
Proposition~\ref{prop:coupling} bounds it by $\alpha\beta_P/(A\eta)$ for
every carrying capacity, and at baseline host uptake lowers it by a
factor of 58 relative to the model without uptake, to
$\mathcal R_P=0.745$. The toxin route has no biological sink, so its
contribution grows in proportion to the carrying capacity, and at the
illustrative baseline it supplies $97\%$ of $\Rz$. In the simulations the
two routes also play different roles. Starting from pollutant alone,
intoxication can begin only through the pollutant route, the toxin route
then amplifies it, and removing toxin toxicity alone returns the solution
to the disease-free equilibrium.

Within the limitations discussed below, the model suggests the
following for remediation practice. A higher carrying capacity,
and hence a larger sustained degrader population, adds both targets and
sinks for the pollutant but only targets for the toxin. In this model it
therefore strengthens the toxin feedback without a matching increase in
the pollutant feedback. Among the process rates,
the threshold is most sensitive to the toxin
parameters, with $\Upsilon^{\Rz}_{\beta_C}=0.972$ and
$\Upsilon^{\Rz}_{\delta_C}=-0.972$ at baseline, so faster toxin decay or
removal lowers $\Rz$ almost proportionally. At baseline, the toxin
released by lysis outweighs the shorter intoxicated period, so faster
lysis raises $\Rz$. Because protected cells do not reproduce, high
constant doses deplete the degraders that remove pollutant and replace
lost biomass. This trade-off disappears if resistant cells grow fast
enough to persist on their own ($\zeta r>\delta$, Section~\ref{sec:Ru}),
and for a single contamination event the resistant cells still remove the
pollutant, so the loss matters mainly if the site is recontaminated. The
computed schedule doses heavily at first and then holds a moderate dose,
and over the treatment window it performs better than every constant dose
at baseline.

Host uptake also limits what our analysis establishes. The sufficient
condition for global stability, $\widetilde{\mathcal R}_0<1$, is the
threshold of the model without host uptake, and it exceeds $\Rz$ by the
amount that uptake removes from the pollutant route (Remark~\ref{rem:gap}).
A Lyapunov function that accounts for uptake might close this gap. The
untreated endemic equilibrium is stable at one-quarter of baseline
toxicity and unstable at baseline, where the simulations approach a
periodic orbit. The change of stability between these two toxicity scales
suggests a Hopf bifurcation, which we leave to future work.

This study has several limitations. The model assumes a well-mixed
volume in which the biomass and contaminants are not diluted, so it does
not describe washout in a flow-through bioreactor, and its dynamics are
deterministic. Exposure is
linear in both contaminants, whereas substrate-inhibition kinetics
\cite{andrews-1968} would saturate it. The class structure is also
simplified. Intoxicated cells either repair or die, resistance is
permanent, resistant cells do not reproduce, and susceptible and
resistant cells degrade pollutant at the same rate. The toxin has no
biological sink, and the contrast between the routes depends on this
assumption. Because $P$ combines
the original contaminant with material released by damaged cells, the
model describes pollutant-equivalent toxicity and does not track the
concentration of a specific compound. It also has no external pollutant
input, so it describes a single contamination event and not continuous
loading. The
parameters were chosen to illustrate the model behavior and have not been
fitted to experimental data, so the numerical results describe the
behavior of the model and are not specific to any organism or
contaminant. The weights in the control objective are likewise not calibrated to
treatment costs, although the computed schedule outperformed the
best constant dose over the range of weights and caps in
Figure~\ref{fig:weightsweep}. The identifiability
study shows that, even with exact structural identifiability, noisy
contaminant measurements recover some parameters poorly, in particular
the abiotic pollutant decay rate.

\section{Conclusions}\label{sec:conclusion}

We formulated bioaugmented remediation as an environmentally transmitted
infection of the degrader population, with a pollutant route that the
hosts consume and a toxin route that they do not. The basic reproduction
number separates the two routes, determines the existence of a unique
endemic equilibrium, and determines the local stability of the
disease-free equilibrium. Host uptake bounds the
pollutant contribution for every carrying capacity, and with a persistent
toxin the toxin route supplies $97\%$ of $\Rz$ at the illustrative
baseline. A computed dose schedule lowers the treatment objective by $15\%$
relative to the best constant dose, whereas sustained high doses can deplete the dividing
biomass. Future work includes fitting the model to experimental data, a
bifurcation analysis of the oscillations, stochastic effects,
flow-through reactors, spatial models with transport of the contaminants,
and networks of treatment units.

\section*{Author contributions}
Arnav Krishnan: Conceptualization, Methodology, Software, Formal analysis,
Visualization, Writing -- original draft; Mohan Parthasarathy: Supervision,
Writing -- review \& editing; Padmanabhan Seshaiyer: Supervision, Writing --
review \& editing. All authors have read and approved the final version of
the manuscript.

\section*{Data and code availability}
No new data were generated in this study. The Python and Julia code that
reproduces all computations and computed figures is available at
\url{https://github.com/arnavkrishnan/mbe-2026-code} and archived on
Zenodo at \url{https://doi.org/10.5281/zenodo.24664795}.

\begingroup
\bibliographystyle{20253121255445}
\bibliography{references}
\endgroup

\end{document}